\documentclass[prapplied,twocolumn,superscriptaddress]{revtex4-2}
\usepackage{xcolor,amsmath,url,graphicx,hyperref,soul}

\usepackage[capitalise]{cleveref}
\newcommand*\dif{\mathop{}\!\mathrm{d}}
\providecommand*{\eu}{\ensuremath{\mathrm{e}}}

\crefname{pluralequation}{Eqs.}{Eqs.}
\Crefname{pluralequation}{Equations}{Equations}
\crefformat{pluralequation}{#2Eqs.~(#1)#3}
\Crefformat{pluralequation}{#2Equations~(#1)#3}

\begin{document}

\title{Recombination of non-equilibrium quasiparticles in disordered superconductors} 

	\author{Steven A. H. de Rooij}
		\email{rooij@physics.leidenuniv.nl}
		\affiliation{SRON - Netherlands Institute for Space Research, Niels Bohrweg 4, 2333 CA Leiden, The
			Netherlands}
		\affiliation{Faculty of Electrical Engineering, Mathematics and Computer Science, Delft University of
			Technology, Mekelweg 4, 2628 CD Delft, the Netherlands}
		\affiliation{Huygens-Kamerlingh Onnes Laboratory, Leiden University, PO Box 9504, 2300 RA Leiden, The Netherlands}
	\author{Kian Syaifoel}
		\affiliation{Faculty of Applied Sciences, Delft University of Technology, Lorentzweg 1, 2628 CJ Delft, The Netherlands}
		\affiliation{I. Physikalisches Institut, Universitaet zu Koeln,	Zuelpicher Straße 77, 50937 Koeln, Germany}
	\author{Thomas Rugers}
		\affiliation{Faculty of Applied Sciences, Delft University of Technology, Lorentzweg 1, 2628 CJ Delft, The Netherlands}
		
	\author{Kevin Kouwenhoven}
		\affiliation{SRON - Space Research Organisation Netherlands, Niels Bohrweg 4, 2333 CA Leiden, The
		Netherlands}
		\affiliation{Faculty of Electrical Engineering, Mathematics and Computer Science, Delft University of
		Technology, Mekelweg 4, 2628 CD Delft, the Netherlands}
		
	\author{Tonny Coppens}
		\affiliation{SRON - Space Research Organisation Netherlands, Niels Bohrweg 4, 2333 CA Leiden, The
		Netherlands}
		
	\author{David J. Thoen}
		\affiliation{SRON - Space Research Organisation Netherlands, Niels Bohrweg 4, 2333 CA Leiden, The
			Netherlands}
		
	\author{Jochem J. A. Baselmans}
		\affiliation{SRON - Netherlands Institute for Space Research, Niels Bohrweg 4, 2333 CA Leiden, The
			Netherlands}
		\affiliation{Faculty of Electrical Engineering, Mathematics and Computer Science, Delft University of
			Technology, Mekelweg 4, 2628 CD Delft, the Netherlands}
	
	\author{Pieter J. de Visser}
		\email{p.j.de.visser@sron.nl}
		\affiliation{SRON - Netherlands Institute for Space Research, Niels Bohrweg 4, 2333 CA Leiden, The
			Netherlands}
\date{\today}
\begin{abstract}
	Disordered superconductors promise to improve superconducting microwave circuits, such as qubits and radiation detectors, but typically show an unexplained excess microwave loss. Non-equilibrium quasiparticles are a prime suspect for this excess loss, and their dynamics dictate the response of microwave kinetic inductance detectors (MKIDs). This calls for a thorough understanding of the quasiparticle dynamics in disordered superconductors. We measure non-equilibrium quasiparticle recombination in disordered $\beta$-Ta by using it as photon absorber of an MKID, and find a strong non-exponential single photon response decay. We vary both the photon wavelength ($402~\text{nm}$ to $1545~\text{nm}$) and quasiparticle occupation volume ($1.4~\text{µm}^3$ to $68~\text{µm}^3$) to test the quasiparticle dynamics model, which includes diffusion and self-recombination, where the photon-induced quasiparticles recombine among themselves. Contrary to common belief, we show that the non-exponential decay is not caused by self-recombination, but by an additional mechanism, which is independent of photon energy. We hypothesize that disorder induces localization of the photon-generated quasiparticles while they relax in energy, such that they recombine fast within localization sites. These results shed light on the non-trivial quasiparticle dynamics in disordered superconductors and uncovers a trade-off between signal-to-noise ratio and photon absorption efficiency in MKIDs.
\end{abstract}
\maketitle

\section{Introduction}\label{sec:intro}
Disordered superconductors have the potential to greatly improve and simplify superconducting microwave circuits, such as quantum chips and radiation detectors. The high resistance in the normal state results in a high kinetic inductance in the superconducting state, enabling simple and small high-impedance circuit elements that are magnetic field resilient. However, the application of disordered superconductors is hindered by excess microwave dissipation, which is unexplained. Possible origins include collective modes \cite{Levy-Bertrand2019,Feigelman2018,Khvalyuk2026}, two-level-systems (TLS)\cite{Kristen2024,Graaf2020,Muller2019} and quasiparticles \cite{Grunhaupt2018,Amin2022}. Although the equilibrium quasiparticle density should be negligible at experimentally relevant temperatures ($T\approx20~\text{mK}$), quasiparticles are believed to cause excess microwave dissipation in moderately disordered superconductors \cite{Charpentier2026}. A non-equilibrium source - such as cosmic rays \cite{Karatsu2019,Martinis2021}, radioactivity \cite{Cardani2021}, stray light \cite{Baselmans2012} or read-out signals \cite{deVisser2012a} - can generate quasiparticles, after which they can localize due to disorder, maintaining a steady-state non-equilibrium quasiparticle density \cite{Bespalov2016a,Feigelman2012}. Therefore, to understand the excess dissipation in disordered superconductors, a thorough understanding of the non-equilibrium quasiparticle dynamics is needed.

A direct probe for the quasiparticle dynamics are the microwave dissipation and kinetic inductance, which can be accurately measured when the superconductor is used as inductive element in a microwave resonator \cite{Zmuidzinas2012}. Using this method at thermal equilibrium, we have recently shown that quasiparticle recombination can be governed localization and delocalization in disordered superconductors at equilibrium \cite{deRooij2025a}.\\
The non-equilibrium quasiparticle dynamics can be probed similarly as the evolution of the dissipation and inductance after absorption of a photon in the superconductor. In this case, we use the superconductor as sensitive element in a microwave kinetic inductance detector (MKID) \cite{Day2003}. The absorbed photon breaks Cooper-pairs and generates quasiparticles, increasing the inductance and microwave dissipation, respectively. These quasiparticles subsequently recombine, which can be tracked by recording the changes in inductance and dissipation. Therefore, when the inductive elements in MKIDs are made from disordered superconductors, the single photon response can teach us the non-equilibrium dynamics of quasiparticles in these superconductors.\\
\begin{figure*}
	\includegraphics[width=.8\textwidth]{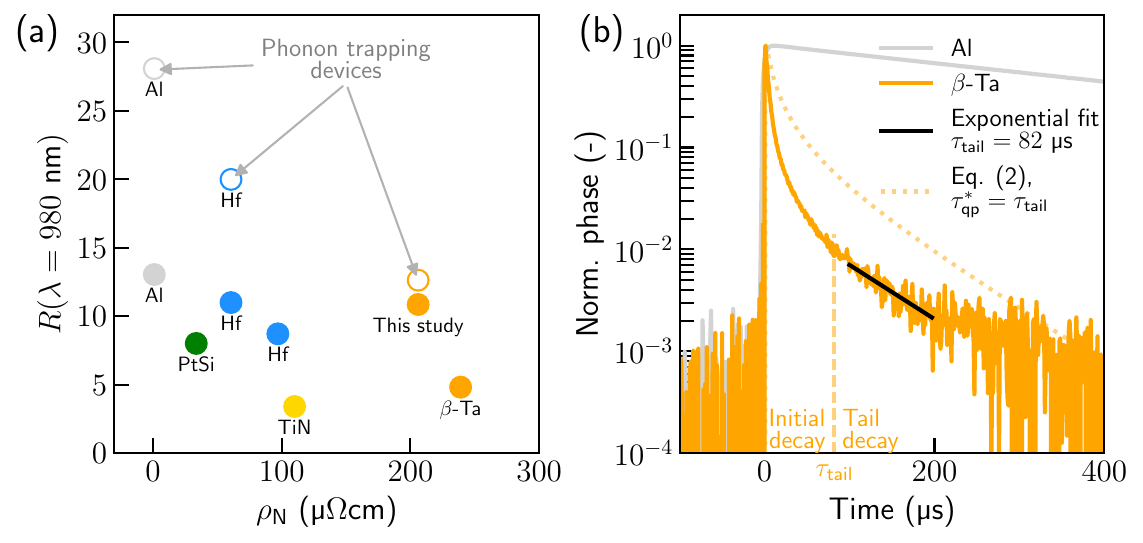}
	\caption{\label{fig:RandPulses}\textbf{Comparison of resolving power and single photon response of different materials. }\textbf{(a)}: Resolving power measured in Refs. \cite{deVisser2021,Szypryt2016,Zobrist2019a,Zobrist2022,Meeker2015,Kouwenhoven2023} at $\lambda\approx980~\text{nm}$, as a function of normal state resistivity. The circles are devices that implement  phonon trapping to limit hot phonon loss during photon energy downconversion \cite{Kozorezov2008b}, either with a thin SiN membrane \cite{deVisser2021} or with an additional layer with low Debye temperature \cite{Zobrist2022}. Apart from this work (see \cref{ap:R}), no MKID from disordered superconductor ($\rho_\text{N}>100~\mu\Omega\text{cm}$) with decent resolving power ($R>10$) has been measured. \textbf{(b)}: Comparison of the Al (gray) and $\beta$-Ta (orange) phase response to a $673~\text{nm}$ single photon. The pulses are normalized to their maximum for comparison. The bath temperature is set to $120~\text{mK}$, and the read-out power is minimized while maintaining a decent signal-to-noise ratio ($-89~\text{dBm}$ for Al and $-100~\text{dBm}$ for $\beta$-Ta). The pulses are averages of a few thousand single photon pulses to suppress noise. The Al data is from the same device as the membrane device presented in Ref. \cite{deRooij2021} and the $\beta$-Ta device is the same as the substrate device in Ref. \cite{deRooij2025a}. The black line shows an exponential fit to the $\beta$-Ta tail decay. The start and end of the black line corresponds to the fit range. The orange dashed line is located at the fitted time constant, $t=\tau_\text{tail}$, after the pulse start. We call the region before this line the initial decay, and after that the tail decay.}
\end{figure*}
From a technological point of view, MKIDs for the visible and near-infrared are in fact pushed to use disordered superconductors to increase the broadband absorption efficiency \cite{deRooij2026}, since the wavelength is too small to use patterned absorbers \cite{Dabironezare2025,Day2024} or antennas \cite{Janssen2013,Day2006}. In this wavelength range, MKIDs can detect single photons and resolve their energy from the pulse height \cite{Kouwenhoven2023}. Their performance is characterized by the resolving power, $R=E_\gamma/\delta E$, with $E_\gamma$ the photon energy and $\delta E$ the uncertainty in the pulse height estimate. An overview of the measured resolving power at approximately $980~\text{nm}$ as a function of the normal state resistance is shown in \cref{fig:RandPulses}(a). Apart from the present work, an MKID with a disordered superconductor absorber (normal state resistivity  $\rho_\text{N}>100~\mu\Omega\text{cm}$) that also has a decent resolving power ($R>10$ at $\lambda=1~\text{µm}$) has not been realized.\\
One of the limiting factors of $R$ is the signal-to-noise ratio of the single photon pulses. If the noise is high compared to the pulse, the excess quasiparticle density created by the photon cannot be estimated accurately. In \cref{fig:RandPulses}(b) we plot the averaged single photon pulse response of Al and disordered $\beta$-Ta. The pulse decay of the $\beta$-Ta absorber is much faster than for Al, resulting in less signal for a single photon, while the noise is usually limited by amplifier or TLS noise and thus comparable for the two MKIDs. A similarly fast single photon pulse decay has also been measured in other disordered superconductors, such as PtSi \cite{Szypryt2016}, Hf \cite{Zobrist2019a} and TiN \cite{Gao2012}. In addition, we observe that the $\beta$-Ta pulse decay is strongly non-exponential. We identify two regimes: the initial decay and tail decay, which are separated in time by the fitted tail decay time, as indicated by the dashed orange line. The exponential fit to the tail decay is shown as the black solid line.\\
To tackle the dissipation problem in disordered superconducting microwave circuits and to improve visible to near-infrared photon energy resolving MKIDs, we must understand the non-equilibrium quasiparticle dynamics in disordered superconductors. To this end, we need to explain the fast, non-exponential decay after a single photon absorption (\cref{fig:RandPulses}(b)).

In this Article, we experimentally show that the non-equilibrium quasiparticle dynamics in disordered superconductors cannot be described by quasiparticle recombination and diffusion. Typically, a non-exponential single photon pulse decay such as in \cref{fig:RandPulses}(b) is attributed to self-recombination of excess quasiparticles: the pair-wise recombination is initially enhanced as the quasiparticle density is increased just after the photon absorption \cite{Fyhrie2020,Zobrist2022}. Slow quasiparticle diffusion in disordered superconductors can enhance this effect \cite{Hu2024}. However, we show that self-recombination cannot explain the non-exponential shape and only arises when we enhance self-recombination by decreasing the quasiparticle volume.\\
We hypothesize that the non-equilibrium quasiparticles generated by the photon relax in energy during the initial decay. Recombination is enhanced during this decay, as quasiparticles recombine in localization sites.

In \cref{sec:model}, we set out the quasiparticle dynamics model, including all interactions between quasiparticles and phonons and their spatial diffusion. In \cref{sec:methods} we introduce the experimental methods to measure the single photon response for various photon energies and quasiparticle volumes, and in \cref{sec:results} we compare the quasiparticle dynamics model with the measured photon response. We discuss possible explanations for the discrepancies in \cref{sec:discussion} and conclude in \cref{sec:conclusion}.
\section{Quasiparticle dynamics model}\label{sec:model}
\subsection{Conventional model}
The conventional quasiparticle dynamics, including self-recombination and phonon effects are described by the Rothwarf-Taylor equations \cite{Rothwarf1967},
\begin{subequations}\label[pluralequation]{eqs:RTeqs}
	\begin{align}
		\frac{\dif \delta n_\text{qp}}{\dif t} &= -\frac{\delta n_\text{qp}}{\tau_\text{qp}} - R \delta n_\text{qp}^2 + \frac{2\delta n_\text{ph}}{\tau_\text{pb}},\label{eq:diffRTqp}\\
		\frac{\dif \delta n_\text{ph}}{\dif t} &= \frac{\delta n_\text{qp}}{2\tau_\text{qp}} + \frac{R\delta n_\text{qp}^2}{2} - \left(\frac{1}{\tau_\text{pb}} + \frac{1}{\tau_\text{esc}}\right){\delta n_\text{ph}},\label{eq:diffRTph}
	\end{align}
\end{subequations}
which we have rewritten in terms of the excess quasiparticle density, $\delta n_\text{qp}=n_\text{qp} - n_\text{qp}^0$, with $n_\text{qp}$ the total density and $n_\text{qp}^0$ the equilibrium density. Similarly, $\delta n_\text{ph}$ is the excess phonon density, where only the phonons are counted that have energy, $\Omega$, large enough to break a Cooper-pair ($\Omega\geq2\Delta_0$).\\
On the right-hand side, the first terms describe recombination with equilibrium quasiparticles, where $\tau_\text{qp}=1/(2Rn_\text{qp}^0)$. Here, $R=2\Delta_0^2/\left((k_\text{B}T_\text{c})^3 N_0 \tau_0\right)$ is the recombination constant, with $2\Delta_0=3.52k_\text{B}T_\text{c}$ the BCS superconducting gap energy, $k_\text{B}$ the Boltzmann constant, $T_\text{c}=0.87~\text{K}$ the critical temperature and $N_0=2.06\times10^4~\text{µeV}^{-1}\text{µm}^{-3}$ the density of states at the Fermi energy. These quantities have been measured for the same $\beta$-Ta film in Ref. \cite{deRooij2025a}. $\tau_0=81~\text{ns}$ is the characteristic electron-phonon scattering time as defined in Ref. \cite{Kaplan1976}. We calculate $\tau_0$ from the temperature-independent part of the recombination time in Ref. \cite{Reizer1986} for disordered superconductors with $ql<1$, where $q$ is the $2\Delta$-phonon wavenumber and $l$ is the electronic mean free path. This results in a recombination constant of $R=50~\text{µm}^3/\text{s}$.\\
The second terms describe self-recombination of excess quasiparticles, as can be understood from the $\delta n_\text{qp}^2$-dependence. The third terms describe the phonon dynamics, with $\tau_\text{pb}=0.82~\text{ns}$ the pair-breaking time. We estimate $\tau_\text{pb}$ from Eq. (30) of Ref. \cite{Kaplan1976}, with the electron-phonon interaction strength and phonon density of states, $\alpha^2(\Omega)F(\Omega)$, calculated from Ref. \cite{Keck1976} using the materials parameters measured in Ref. \cite{deRooij2025a} and the phonon properties from Ref. \cite{Abadias2019}. The phonon escape is controlled by the phonon escape time, $\tau_\text{esc}$. We use Eq. (51) of Ref. \cite{Eisenmenger1976} to calculate the phonon trapping factor, $(1 + \tau_\text{esc}/\tau_\text{pb})=3.8$, with the transverse phonon transparency set to $5.4\%$ for $\beta$-Ta on a SiN substrate \cite{deRooij2025a}. This gives $\tau_\text{esc}=2.3~\text{ns}$.\\
When using \cref{eqs:RTeqs}, we assume quasi-equilibrium: all photon-generated quasiparticles are relaxed to the gap edge in much shorter times scales than pair-breaking and recombination, such that we can ignore the energy dependence of the scattering times (i.e., we take $\tau_\text{qp}(\Delta_0)$, $\tau_\text{pb}(2\Delta_0)$ and $\tau_\text{esc}(2\Delta_0)$) and simply count the quasiparticles and the phonons. We assume the downconversion of the photon energy to quasiparticles and phonons to be much faster than quasiparticle recombination, which is usually the case \cite{Kozorezov2000,Kozorezov2012}. In \cref{subsec:inicond} we will elaborate on this downconversion process. \Cref{eqs:RTeqs} is the starting point for our quasiparticle dynamics model.\\
Usually, the phonon and quasiparticles dynamics are separated by assuming that $1/\tau_\text{pb} + 1/\tau_\text{esc} \gg R n_\text{qp}$, such that the two rate equations can be decoupled \cite{Gray1969,Wilson2004}. For the parameters given above, this means that the quasiparticle density should be lower than $n_\text{qp}<3.3\times10^7~\text{µm}^{-3}$, which is practically always the case. By decoupling the equations and performing separation of variables, the solution becomes \cite{Fyhrie2018,deRooij2026},
\begin{equation}\label{eq:dnqpt}
	\delta n_\text{qp}(t) = \frac{2 n_\text{qp}^0}{\left(1 + 2 n_\text{qp}^0/\delta n_\text{qp}(0)\right)\eu^{t/\tau_\text{qp}^*}-1},
\end{equation}
with $\tau_\text{qp}^*=(1 + \tau_\text{esc}/\tau_\text{pb})\tau_\text{qp}$. For small photon excitations, $\delta n_\text{qp}(0) \ll n_\text{qp}^0$, self-recombination can be neglected, and the decay is a single exponential with a decay time $\tau_\text{qp}^*$. In the opposite limit, $\delta n_\text{qp}(0) \gg n_\text{qp}^0$, the first part of the decay is approximately $1/t$-like. After $t=\tau_\text{qp}^*$, the decay has an exponential tail with $\tau_\text{qp}^*$ as decay time. Typically, this self-recombination scenario is assumed to be the cause of non-exponential photon pulses.\\
However, this interpretation cannot explain the vastly different pulse shapes of Al and $\beta$-Ta in \cref{fig:RandPulses}(b). The inductive elements of the MKIDs have similar volume, are measured at a similar $T/T_\text{c}$ \footnote[1]{The quasiparticle volumes are equal within a factor 1.5. The $T_\text{c}$ of $\beta$-Ta is $0.87~\text{K}$ \cite{deRooij2025a} and of Al is $1.26~\text{K}$ \cite{deRooij2021}, meaning that for the same $T=120~\text{mK}$, the $T/T_\text{c}$ is lower for the Al. Taking this difference into account, we would expect from \cref{eq:dnqpt} more non-exponential behavior for Al, while we observe the opposite.} and are excited with the same photon energy. The simple self-recombination scenario above would therefore predict the same pulse shape, yet they are strikingly different.\\
Besides that, if we anyway assume self-recombination to cause the $\beta$-Ta pulse shape, we run into problems when calculating the excess and equilibrium quasiparticle densities. If we equate the tail decay time in \cref{fig:RandPulses}(b) to $\tau_\text{qp}^*$, that implies an equilibrium quasiparticle density of $n_\text{qp}^0=160~\text{µm}^{-3}$. A photon with energy $E_\gamma$ generates an excess quasiparticle density of,
\begin{equation}\label{eq:dnqp0}
	\delta n_\text{qp}(0)=\eta_\text{pb} \frac{E_\gamma}{\Delta_0 V_\text{qp}},
\end{equation}
with $\eta_\text{pb}$ the pair-breaking efficiency, which we set to the maximum of $59\%$ \cite{Guruswamy2014, deVisser2015}, and $V_\text{qp}$ is the quasiparticle volume in which the photon is absorbed. For a $673~\text{nm}$-photon and $V_\text{qp}=36~\text{µm}^3$, as is the case for \cref{fig:RandPulses}(b), the excess quasiparticle density is $\delta n_\text{qp}(0)=380~\text{µm}^{-3}$. This is only slightly larger than $n_\text{qp}^0$ and cannot cause a large non-exponential behavior as we observe. For a significant non-exponential decay at least $\delta n_\text{qp}(0)/n_\text{qp}^0>100$ is needed \cite{deRooij2026}. Even if we set $n_\text{qp}^0$ and $\tau_\text{qp}^*$ individually, and assume $n_\text{qp}^0$ to be the thermal equilibrium density at the bath temperature used in \cref{fig:RandPulses}(b) we get $n_\text{qp}^0(120~\text{mK})=10~\text{µm}^{-3}$. The decay predicted by \cref{eq:dnqpt} with this $n_\text{qp}^0$ and with $\tau_\text{qp}^*=\tau_\text{tail}$ from the exponential fit, is shown in \cref{fig:RandPulses}(b) as the dotted curve. This does not explain the observed non-exponential decay. Therefore, this simple self-recombination scenario cannot explain the observed non-exponential decay of the single photon response.

\subsection{Extended model: additional recombination and diffusion}
\begin{figure*}
	\includegraphics[width=\textwidth]{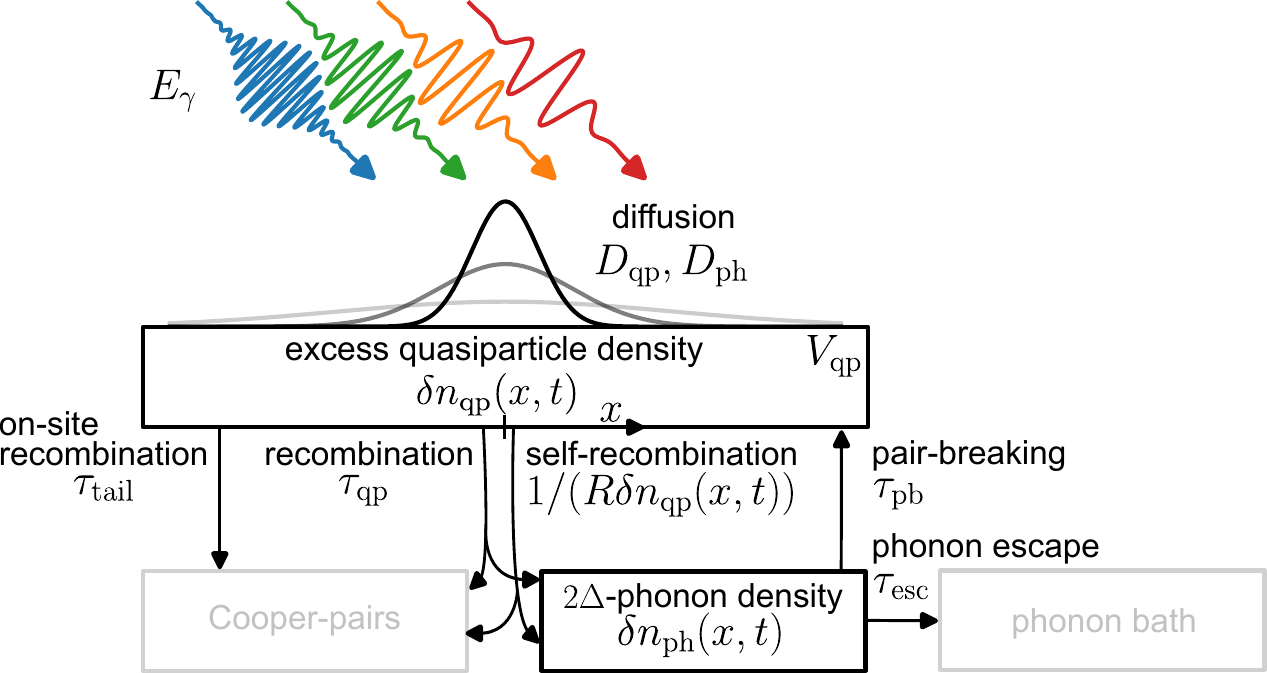}
	\caption{\label{fig:diffqprecmodel} \textbf{Schematic illustrating the different levels and transitions included in the model.} The gray boxes are levels that are implicitly included, and the black boxes are the two levels described by \cref{eqs:diffRT}.  $E_\gamma$ is the photon energy corresponding to the four laser wavelengths of 402 nm, 673 nm, 986 nm, and 1545 nm, as illustrated by the blue, green, orange and red curvy arrow at the top. Each transition is depicted as an arrow, with the name and time constant next to it.}
\end{figure*}
We will therefore keep the full rate equations given by \cref{eqs:RTeqs} and add two relevant terms. First, we take into account that at low temperatures, the equilibrium quasiparticle recombination rate is decoupled from the quasiparticle density \cite{deRooij2021}. For disordered superconductors, quasiparticles can localize and recombination is enhanced by on-site recombination \cite{deRooij2025a}. We could include this in the model by adding a separate level for the localized quasiparticle density, e.g. $\delta n_\text{loc}$ \cite{Wilson2004,deRooij2025a}. However, we would need to introduce localization, delocalization and on-site recombination terms in \cref{eqs:RTeqs}, of which the rates are unknown and cannot be determined by the present experiments.\\
We therefore incorporate the effects of localization by adding a term $-\delta n_\text{qp}/\tau_\text{tail}$ to \cref{eq:diffRTqp}, with $\tau_\text{tail}$ from an exponential fit to the experimentally observed tail decay. This way, the quasiparticle density and tail decay time are decoupled, while we only add one parameter ($\tau_\text{tail}$) which we can determine from the measurement. This way, the $1/t$-behavior ($R\delta n_\text{qp}^2$-term) and tail decay time ($\tau_\text{tail}$-term) can be tuned separately. We omit a similar $\tau_\text{tail}$-term in the phonon rate equation, since the enhanced on-site recombination of localized quasiparticles emits a phonon with less than $2\Delta_0$ energy, which is very unlikely to break a Cooper-pair \cite{deRooij2025a}.

Second, we take diffusion into account. A key difference between disordered $\beta$-Ta and Al is the resistivity. This is a factor 100 higher for $\beta$-Ta, which makes electronic diffusion approximately a factor 100 slower. Specifically, for the Al in \cref{fig:RandPulses}(b) at $120~\text{mK}$ bath temperature, it takes $2~\text{µs}$ for an impulsive point source of quasiparticles to diffusive over $100~\text{µm}$, while for $\beta$-Ta that takes $240~\text{µs}$. Comparing those numbers to the timescales of the pulses, we conclude that the spatial distribution of quasiparticles after photon excitation is non-uniform in $\beta$-Ta, while for Al it is approximately uniform. This effect enhances self-recombination, as the local quasiparticle density is enhanced in $\beta$-Ta compared to Al.\\
To account for quasiparticle diffusion, we make the excess quasiparticle and phonon densities position dependent ($\delta n_\text{qp}(x,t)$ and $\delta n_\text{ph}(x,t)$) and add a diffusion term to \cref{eq:diffRTqp}. This results in,
\begin{widetext}
\begin{subequations}\label[pluralequation]{eqs:diffRT}
	\begin{align}
		\frac{\dif \delta n_\text{qp}(x,t)}{\dif t} &= -\frac{\delta n_\text{qp}(x,t)}{\tau_\text{qp}} - R \delta n_\text{qp}(x,t)^2 + \frac{2\delta n_\text{ph}(x,t)}{\tau_\text{pb}} - \frac{\delta n_\text{qp}(x,t)}{\tau_\text{tail}} + D_\text{qp} \nabla^2 \delta n_\text{qp}(x,t),\label{eq:diffRTqp_dif}\\
		\frac{\dif \delta n_\text{ph}(x,t)}{\dif t} &= \frac{\delta n_\text{qp}(x,t)}{2\tau_\text{qp}} + \frac{R\delta n_\text{qp}(x,t)^2}{2} - \left(\frac{1}{\tau_\text{pb}} + \frac{1}{\tau_\text{esc}}\right){\delta n_\text{ph}(x,t)} + D_\text{ph} \nabla^2 \delta n_\text{ph}(x,t),\label{eq:diffRTph_dif}
	\end{align}
\end{subequations}
\end{widetext}
This rate-equation model is sketched in \cref{fig:diffqprecmodel}.

We set the quasiparticle diffusion constant to \cite{Martinis2009, Narayanamurti1978, Ullom1998a},
\begin{equation}\label{eq:diffqp}
	D_\text{qp} = D \sqrt{\frac{2 k_\text{B}T_\text{eff}}{\pi \Delta_0}},
\end{equation}  
where $D=0.74~\text{cm}^2/\text{s}$ is the normal state diffusion constant in $\beta$-Ta as measured in Ref. \cite{deRooij2025a} and $T_\text{eff}$ is the effective electronic temperature. We estimate $T_\text{eff}=100~\text{mK}$ from the saturation temperature of $\tau_\text{tail}$, see \cref{ap:tail}. Below this temperature, the single photon response becomes independent of bath temperature.\\
We also include phonon diffusion in \cref{eq:diffRTph_dif}, and we estimate the phonon diffusion constant from the mean free path of diffusive scattering on the volume walls to be $D_\text{ph}=0.65~\text{cm}^2/\text{s}$ \cite{Syaifoel2024}. In this estimate, we neglect phonon-electron interactions in the estimation of $D_\text{ph}$, since the mean phonon scattering time on the walls is approximately $3D_\text{ph}/v_\text{s}^2\approx50~\text{ps}$, with $v_\text{s}$ the properly averaged sound velocity. This is shorter than the phonon-electron inelastic scattering times, which is given by $\tau_\text{pb}$ for pair-breaking and much longer than that for scattering \cite{Kaplan1976}. We also ignore any position dependence of $D_\text{qp}$ and $D_\text{ph}$. Including a position dependent $D_\text{qp}$ from an effective quasiparticle temperature based on the local quasiparticle density, is possible, but does not alter the results significantly \cite{Syaifoel2024}.\\
The phonon diffusion constant is comparable to the quasiparticle diffusion constant, $D_\text{ph}\sim D_\text{qp}$. Therefore, diffusion will primarily take place via quasiparticles if $\tau_\text{qp}\gg\left(1/\tau_\text{pb}+1/\tau_\text{esc}\right)^{-1}$, which is the case for the parameters given above. 

\subsection{Initial condition: photon energy downconversion}\label{subsec:inicond}
We set the initial condition such that $\delta n_\text{qp}(0) + 2\delta n_\text{ph}(0) = \eta_\text{pb} E_\gamma / (\Delta_0 V_\text{qp})$, integrated over the volume, $V_\text{qp}$. When the phonon pair-breaking is much faster than recombination, this results in \cref{eq:dnqp0}. As we will see later, \cref{eq:dnqp0} accurately describes the pulse height for all four laser wavelengths.\\
We set the phonon and quasiparticle initial spatial distribution to a Gaussian distribution. We estimate the width based on the phonon and quasiparticle diffusion length during the last two stages of the downconversion process from photon energy to quasiparticles. When the photon is absorbed by the superconductor, a cascade of electron-electron, electron-phonon and phonon-electron interactions sets off, which is collectively called downconversion \cite{Kozorezov2000,Kozorezov2007,Kozorezov2012,Kozorezov2017}. Different stages can be identified, characterized by which interaction dominates. The duration of the downconversion process is controlled by the last stages, since the average particle energy goes down as the downconversion progresses and therefore the interaction times go up. In the last two stages the photon energy is successively contained in the phonon and the quasiparticle systems. The phonon stage duration is given by $t_\text{I}\approx 2\tau_\text{pb}(\Omega_1)=0.66~\text{ns}$, where $\hbar\Omega_1=\sqrt{3 (k_\text{B}T_\text{c})^3 / (\pi \Delta_0 \tau_\text{ph}^0)}$ \cite{Kozorezov2000}. We calculate $\tau_\text{pb}(\Omega)$ from Eq. (27) of Ref. \cite{Kaplan1976} and use $T_\text{eff}=100~\text{mK}$. The quasiparticle stage duration can be estimated as $t_\text{II} = \tau_\text{scat}(4.5\Delta_0)\approx0.77~\text{ns}$ \cite{Kozorezov2000}, where we use Eq. (8) of Ref. \cite{Kaplan1976} with $\tau_0 = 81~\text{ns}$. This leads to a total diffusion length in two dimensions during downconversion of, $\sqrt{4D_\text{ph}t_\text{I}}+\sqrt{4D_\text{qp}t_\text{II}}=0.67~\text{µm}$. 

With the parameters and initial condition known, we solve \cref{eqs:diffRT} numerically with the Crank-Nicolson method in the time dimension and the finite volume method in one spatial dimension, as outlined in Ref. \cite{Syaifoel2024}. Diffusion in the other two dimensions reaches the metal boundaries within $1.3~\text{µs}$ for the width, and $3.3~\text{fs}$ for the thickness, which we therefore neglect. To account for the response time of the resonator, we convolve the resulting solution for $\delta n_\text{qp}(t)$, with $e^{-t/\tau_\text{res}}/\tau_\text{res}$, where $\tau_\text{res}=Q/(\pi f_0)$ is the resonator ring time. For our devices, typically $\tau_\text{res}\approx 0.5~\text{µs}$.

To convert the calculated $\delta n_\text{qp}(t)$ to MKID response, we measure the quality factors (internal $Q_\text{i}$, coupling $Q_\text{c}$ and loaded $Q=Q_\text{i}Q_\text{c}/(Q_\text{i}+Q_\text{c})$) and resonance frequency ($f_0$) of the MKID by sweeping the probe frequency and fitting a Lorentzian resonance curve. We perform this measurement at different bath temperatures to obtain the quasiparticle responsivities in amplitude ($\delta\!A$, dissipative response), $\dif \delta\!A /\dif n_\text{qp}=2Q(T) \dif (1/Q_\text{i}) / \dif n_\text{qp}$, and phase ($\theta$, inductive response), $\dif\theta/\dif n_\text{qp} = -4Q(T) \dif (\delta f/f_0) / \dif n_\text{qp}$ \cite{deRooij2026}. We multiply the convoluted solution of $\delta n_\text{qp}(t)$ with these responsivities to compare the model to the measured single photon pulses. 
\section{Experimental Methods}\label{sec:methods}
\subsection{MKID designs}
To measure the quasiparticle decay in disordered $\beta$-Ta, we design MKIDs with the NbTiN as capacitive (insensitive) part and $\beta$-Ta as inductive (sensitive) part. The NbTiN is patterned as a double interdigitated capacitor (IDC) structure to minimize TLS noise \cite{Noroozian2009} and minimize current density in that section. We make sure the current in the $\beta$-Ta is uniform over its length and width. The $\beta$-Ta inductive section is shorted to the NbTiN ground plane, such that the current is maximum in the inductive section. Since the NbTiN has a much larger superconducting gap ($T_\text{c}=14~\text{K}$), the quasiparticles created are trapped in the $\beta$-Ta section. We can thus equate $V_\text{qp}$ to the $\beta$-Ta volume. As additional variation, the $\beta$-Ta is either placed on a SiN membrane or on a SiN/Si substrate. This tunes the phonon escape to the bath. We expect an increase in the phonon trapping of a factor 29 \cite{deRooij2025a,deVisser2021}. The MKID is coupled capacitively to a co-planar waveguide transmission line with a T-coupler. We tune the MKID resonance frequency by changing the NbTiN IDC fingers and the coupling quality factor ($Q_\text{c}$) by changing the length and distance to the transmission line of the T-coupler. These devices are the same as presented in Ref. \cite{deRooij2025a}. An example is shown in \cref{fig:SPRmeasmodel}(a).

\subsubsection*{Quasiparticle volume experiment}
To explicitly study the spatial diffusion of quasiparticles, we tune $V_\text{qp}$ by designing a separate set of MKIDs. We divide the $\beta$-Ta absorber in sub-volumes of various sizes, by adding NbTiN barriers with various distances to the $\beta$-Ta inductor of each MKID. The total $\beta$-Ta volume is kept approximately constant. We design these MKIDs as half-wave resonators to ensure that the current in the relatively long $\beta$-Ta wire remains uniform. These devices are shown in \cref{fig:subvolumes}(a).

\subsection{Fabrication}
The devices are fabricated on Si substrates, both sides coated with a low-pressure chemical vapor deposited (LPCVD) SiN layer of 150 nm thick, (membrane devices) or sapphire substrates ($V_\text{qp}$ devices). First, the NbTiN is sputtered to a thickness of 150 nm, which is then patterned with an SF\textsubscript{6} reactive ion etch (RIE). By adding oxygen, this etch is isotropic and creates sloped edges, which improves galvanic connection to the $\beta$-Ta. Then, polyimide is spin-coated and patterned to create metallic ($\beta$-Ta) bridges over the co-planar waveguide transmission line, such that the ground planes on either side have the same electric potential. Such a bridge is visible in \cref{fig:SPRmeasmodel}(a) in the lower left corner. Lastly, after a dilute (10\%) HF dip to remove oxides, the $\beta$-Ta is sputtered at room-temperature and patterned with the same RIE.\\
For the membrane devices, first the frontside SiN is patterned in patches and the backside SiN is patterned with holes centered below those patches. After NbTiN, polyimide and $\beta$-Ta deposition and patterning, the sample is clamped in an etching holder, such that the backside can be exposed to a $25\%$ KOH solution at $75^\circ\text{C}$. This etches the Si substrate and suspends the frontside SiN patches, forming a membrane.

\subsection{Setup and measurement}\label{subsec:setupmeas}
We mount the samples in a dilution refrigerator with a base temperature of 20 mK. Apart from the thermal $50~\text{K}$- and $4~\text{K}$-shields, the sample is shielded at the mixing chamber stage from magnetic fields by a CRYOPHY shield and superconducting Nb shield. The sample is shielded from stray-light by a box-in-a-box setup \cite{Baselmans2012}. The outer box includes a fiber feed-through and collimator lens to illuminate the sample. The inner box includes an aperture to only illuminate the center of the sample, where the MKIDs are located \cite{Kouwenhoven2023}. We couple lasers of various wavelengths ($402~\text{nm}$, $673~\text{nm}$, $986~\text{nm}$ and $1545~\text{nm}$) to the fiber and attenuate the intensity such that we absorb approximately 100 photons per second in each MKID. This is equivalent to an optical power on the entire chip area of approximately $40~\text{fW}$.

With a homodyne microwave measurement scheme, we measure the forward transmission ($S_{21}(f)$) at resonance frequency of each MKID with a sampling frequency of $1~\text{MHz}$. We vary the on-chip microwave read power ($P_\text{read}$) between bifurcation power, where the resonance curve becomes hysteric due to feedback effects \cite{Swenson2013,deVisser2010}, and the noise floor of $S_{21}$. Typically, we probe the MKIDs at $8~\text{dB}$ below bifurcation to minimize non-equilibrium effects such as a modified density of states \cite{Semenov2016} and quasiparticle redistribution \cite{deVisser2014b,Fischer2023}. We translate the complex $S_{21}$ to an amplitude ($\delta\!A$) and phase ($\theta$), as the scaling and rotation with respect to the pre-recorded resonance circle in the complex $S_{21}$-plane \cite{Barends2008a}. For each MKID and  temperature, photon wavelength and microwave power setting, we record 40 time streams of $1~\text{s}$, such that we obtain a few thousand single photon pulses.\\
To capture the full quasiparticle decay, we eliminate noise by averaging the individual single photon pulses \cite{deRooij2026}. We extract the pulses from the data stream by applying a moving average with a window of 10 data points (i.e., $10~\text{µs}$) and then calculating the prominence of peaks in the phase data. Prominence is a measure of how much one data point stands out from the surrounding data points. The prominence of a data point is defined as the difference between the data point and the minimum of the data stream in the interval where the values are consecutively lower than the data point. This is calculated for two intervals: starting from the data point, going to the left and to the right. The minimum of these two differences defines the prominence of the data point \cite{zotero-item-1233}. We set the prominence threshold to 10 times the standard deviation of the noise, which we estimate as the 16th and 50th percentile of the data without moving average (i.e., we assume Gaussian noise and estimate the standard deviation from the lower-half of the data such that we exclude pulses, which are positive in phase). This gives us the location of all pulses in the phase data stream.\\
Then, we select the single photon pulses by first eliminating all pulses that are in the same pulse window, which we set to $100~\text{µs}$ before the pulse and $400~\text{µs}$ after. After that, we select the pulses with a prominence in the range of $\pm 3$ standard deviations around the mean of the main peak in the prominence distribution, which we obtain from a Gaussian kernel density estimate.\\
Finally, we align the extracted single photon pulses in time by their rising edges, which are as fast as $\tau_\text{res}=0.5~\text{µs}$. Since this is faster than the sampling rate ($1~\text{MHz}$), we first upsample the pulse to 10 times more data points by padding the faster Fourier transform with zeros and transforming back to time domain. After aligning the pulse, we downsample again to the $1~\text{MHz}$ data. We eliminate offsets by subtracting the average of the $100~\text{µs}$ noise before the pulse and average all found pulses. An example of an average pulse obtained this way is shown in \cref{fig:RandPulses}(b).\\
In \cref{ap:R} we use the individual single photon pulses to estimate the resolving power. By using the average pulse as pulse model and noise streams without pulses as noise model, we optimally estimate the amplitude of each single photon pulse and obtain the resolving power from the width of the amplitude distribution. The obtained resolving power is shown in \cref{fig:RandPulses}(a).

\section{Results}\label{sec:results}
\subsection{Photon energy dependence}
\begin{figure*}
	\includegraphics[width=.8\textwidth]{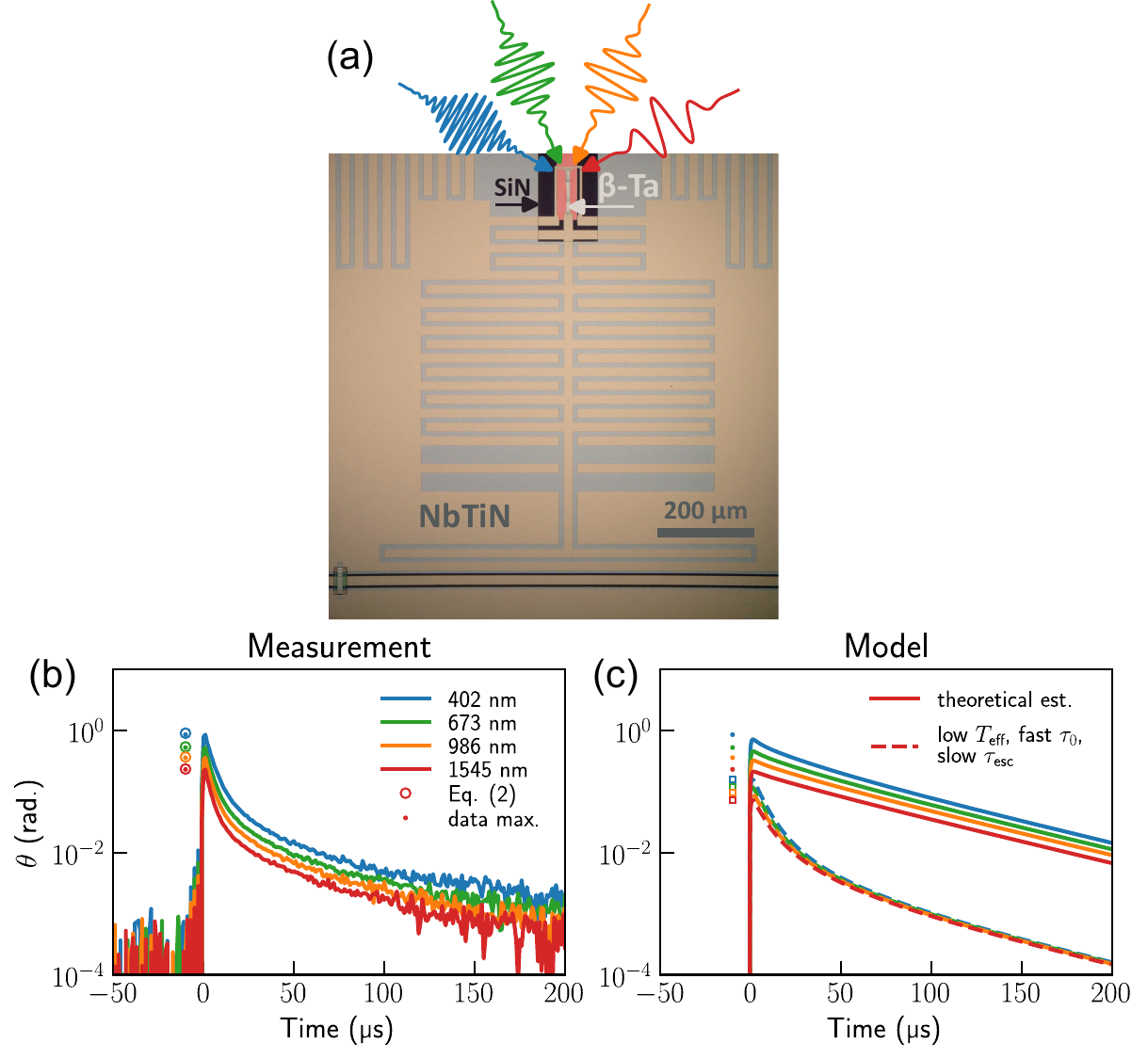}
	\caption{\label{fig:SPRmeasmodel} \textbf{Measured and calculated single photon pulse response for different photon energies.} \textbf{(a)}: Micrograph of the MKID used to measure the single photon pulses. The $\beta$-Ta inductor is fabricated on a 110 nm thick SiN membrane, which is highlighted in red. \textbf{(b)}: Measured, averaged single photon pulse response to four different photon energies, indicated by the color of the curve. The data is from the same MKID as \cref{fig:RandPulses}(b), at a read-out power of $-99~\text{dBm}$ and at $20~\text{mK}$ bath temperature. The circles in (b) give the theoretical maximum for the pulse height, given by \cref{eq:dnqp0}. The dots in (b) and (c) give the measured maximum. \textbf{(c)}: The solid lines give the result of the model (\cref{eqs:diffRT}) with the parameters from theoretical estimates given in \cref{sec:model}. The estimated parameters are $T_\text{eff}=100~\text{mK}$, $\tau_0=81~\text{ns}$, $\tau_\text{pb}=0.81~\text{ns}$ and $\tau_\text{esc}=2.3~\text{ns}$. $T_\text{c}=0.87~\text{K}$ and $N_0=2.06\times10^4~\text{µeV}^{-1}\text{µm}^{-3}$ are determined via measurements. The initial quasiparticle and phonon distributions are set to a Gaussian distribution with a width of $0.67~\text{µm}$. The dashed lines are model results with adjusted parameters: $T_\text{eff}\rightarrow T=20~\text{mK}$, $\tau_0\rightarrow 10^{-6}\tau_0=81~\text{fs}$ and $\tau_\text{esc}=2.8~\text{µs}$ given by the initial decay time as obtained from an exponential fit to the $\delta\!A$ response. The squares give the maxima of the curves with adjusted parameters.}
\end{figure*}
The resulting averaged pulse response for various wavelength photons is shown in \cref{fig:SPRmeasmodel}(b). For simplicity, we will only consider the inductive phase response from $\beta$-Ta on a membrane. The amplitude response lacks the tail decay, which we discuss in detail in \cref{ap:ampl}. In \cref{ap:membrane} we additionally show that the membrane and substrate devices have the same pulse response, meaning that phonon trapping ($\tau_\text{esc}$ in \cref{eq:diffRTph_dif}) does not have an effect on the quasiparticle recombination. We will come back to this point in the discussion (\cref{sec:discussion}).\\
The solid lines in \cref{fig:SPRmeasmodel}(c) are the model results with the parameters estimated in \cref{sec:model}. It is clear that the model does not predict the non-exponential decay as observed in the data. Only for the high energetic photon, the model pulse slightly deviates from a single exponential, but far less than what is observed in \cref{fig:SPRmeasmodel}(b). Even though the spatial spread of the excess quasiparticles is taken into account by the diffusion term, the exponential $\tau_\text{tail}$-term quickly dominates over the $R\delta n_\text{qp}^2$-term, which results in a single exponential. This indicates that the equilibrium quasiparticle recombination ($\tau_\text{tail}$) is too fast compared to $\tau_0$ to allow for self-recombination at these excess quasiparticle densities.

To come to a non-exponential pulse shape, we must therefore tune the parameters of this model. Specifically, to let the $R \delta n_\text{qp}^2$-term dominate the first part of the pulse, we set $\tau_0\rightarrow10^{-6}\tau_0$. In addition, we must be in the high excitation regime, $\delta n_\text{qp}(0)\gg n_\text{qp}^0$. We can achieve this by setting $T_\text{eff}\rightarrow T=20~\text{mK}$, such that $n_\text{qp}^0=7.3\times10^{-28}~\text{µm}^{-3}$. Note that this is 24 orders of magnitude smaller than the smallest measured quasiparticle density \cite{Connolly2024}, and therefore very unlikely to be physically correct. Nevertheless, we illustrate with this what kind of decays the model (\cref{eqs:diffRT}) predict, when we are in a different regime than estimated in \cref{sec:model}.\\
These adjusted parameters increase self-recombination substantially, making the initial decay truly $1/t$-like. However, we observe in the measured curves in \cref{fig:SPRmeasmodel}(b), that the first part of the initial decay does not exactly follow a pure $1/t$-decay, but a much slower decay. In terms of the quasiparticle dynamics model (\cref{eqs:diffRT}), this could be understood as a phonon bottleneck \cite{Rothwarf1967,Johnson1991}: just after photon absorption, recombination is faster than the phonon escape and pair-breaking, resulting in a quasiparticle decay that is limited by $2\tau_\text{esc}$. We therefore set $\tau_\text{esc}=2.8~\text{µs}$, which is half of the exponential decay time fitted to amplitude pulse. The resulting solutions are shown in \cref{fig:SPRmeasmodel}(b) as the dashed lines. The squares to the left of the curves give their maxima, which can be compared to the dots which are the measured maxima from \cref{fig:SPRmeasmodel}(b).

With these adjusted input parameters, the model (\cref{eqs:diffRT}) produces similar pulse shapes as the measured pulse, but it still fails to describe the measurements. We observe two discrepancies: (1) the pulse height is lower in the model pulses, and (2) the tail decays overlap in the model, while in the data the entire pulse height scales with photon energy. The first discrepancy is a consequence of the fast recombination and slow phonons. Part of the photon energy is stored in the phonon system, which only later (when recombination becomes slower than phonon pair-breaking) is converted into quasiparticles. The dots and circles in \cref{fig:SPRmeasmodel}(a) indicate the measured pulse height and theoretical estimate from \cref{eq:dnqp0}, respectively. Since the dots and circles align, we conclude that, after the single photon absorption, approximately all available photon energy is converted to quasiparticles and not to $2\Delta_0$-phonons. This implies that recombination is always slower than pair-breaking by phonons, and increasing $R$ by a factor $10^6$ is not physically correct. The recombination dynamics is at least as slow as the resonator ring time of $0.56~\text{µs}$ during the entire decay. Additionally, we conclude that $\eta_\text{pb}=0.59$, and that there is no major hot phonon loss, as this would reduce $\eta_\text{pb}$ \cite{Guruswamy2014}.\\
The second discrepancy is an important observation that brings us to one of our main conclusions. A consequence of self-recombination is that the pulse shape is always dependent on the photon energy. A higher photon energy gives more excess quasiparticles, which enhances the self-recombination. Since we observe that the measured pulse response scales with photon energy and its shape is not dependent on photon energy, we conclude that the non-exponential behavior is not caused by self-recombination.\\

\subsection{Quasiparticle volume dependence}\label{subsec:Vqp}
\begin{figure*}
	\includegraphics[width=.8\textwidth]{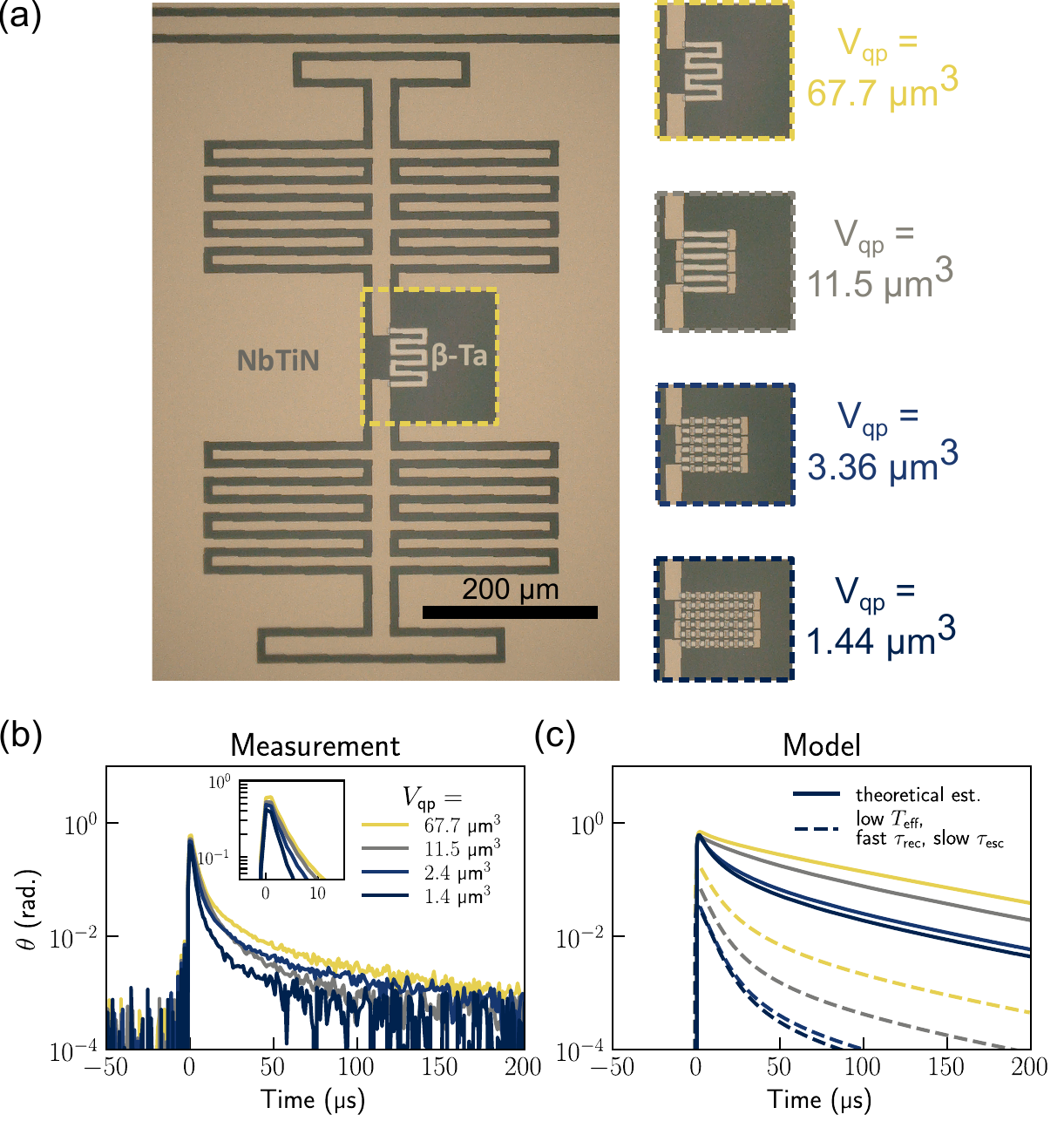}
	\caption{\label{fig:subvolumes} \textbf{Measured and calculated single photon pulse response for various excess quasiparticle volumes.} \textbf{(a)}: Micrograph of the device with the largest quasiparticle volume. On the right, the $\beta$-Ta inductors of the other devices are shown. The width of the $\beta$-Ta is $6~\text{µm}$, the thickness is $44~\text{nm}$ and the total length is approximately $270~\text{µm}$. The dashed boxes correspond to the different quasiparticle volumes given in panel (b). \textbf{(b)}: Measured average single photon phase response for different quasiparticle volumes, indicated by the color. The inset shows a zoom-in of the initial decay. The photon wavelength is $402~\text{nm}$, the read-out power is around $-100~\text{dBm}$, chosen such that the internal power in the MKIDs does not vary more than $2.5~\text{dB}$. The resonance frequencies are between $8.0~\text{GHz}$ and $8.8~\text{GHz}$ and the coupling quality factors are between 10.000 and 20.000. The internal quality factors are typically $1\times10^5$ to $5\times10^5$. \textbf{(c)}: Model curves with the same parameters as in \cref{fig:SPRmeasmodel}(c), but with the diffusion volume set to the corresponding $V_\text{qp}$. For the adjusted parameters (dashed lines), we set $\tau_\text{esc}=6~\text{µs}$, which is approximately twice the fastest decay time in the initial decay of the measured pulses.}
\end{figure*}
Instead of changing $T_\text{eff}$, we could choose to decrease the diffusion constant, $D_\text{qp}$, to achieve the high excitation regime locally. Since $D_\text{qp}$ influences the local quasiparticle density only weakly, it should be orders of magnitude lower than the predictions by \cref{eq:diffqp} to obtain non-exponential behavior. This is also concluded in Ref. \cite{Hu2024}, where the authors use a similar model as \cref{eqs:diffRT} for disordered TiN photon resolving MKIDs. They use $D_\text{qp}$ and $\eta_\text{pb}$ as fit parameters, and find that $D_\text{qp}$ should be 3 orders of magnitude lower than \cref{eq:diffqp} to explain the non-exponential behavior (using a single wavelength).\\
To test \cref{eq:diffqp} and gain more insight into quasiparticle diffusion, we perform a separate experiment in which we constrain the volume that the excess quasiparticles can occupy, $V_\text{qp}$. We constrain the quasiparticles by adding NbTiN barriers to the $\beta$-Ta inductor. We choose the quasiparticle volumes such that the quasiparticles do not reach the end of the $\beta$-Ta wire after $200~\text{µs}$ for the largest volume, while they occupy the smallest volume within $1~\text{µs}$, according to \cref{eq:diffqp}. An image of these devices is shown in \cref{fig:subvolumes}(a). The averaged single photon pulse response to 402-nm-photons are shown in \cref{fig:subvolumes}(b) for the various quasiparticle volumes. Panel (c) shows the model predictions (\cref{eqs:diffRT}) with the same parameters used as in \cref{fig:SPRmeasmodel}(c).\\
Also in this case, we see that the model does not describe the data. For the larger quasiparticle volumes and theoretically estimated parameters (solid yellow curves) the model predicts an exponential decay, and the adjusted parameters (dashed curves) again predict a lower pulse height than measured, similar to \cref{fig:SPRmeasmodel}(c). However, at smaller quasiparticle volumes, a similarity between model and experiment can be observed: in both the data and the model with theoretically estimated parameters (solid lines), the initial decay is faster when the quasiparticle volume is decreased. The inset in \cref{fig:subvolumes}(b) shows a zoom-in for the initial decay, which becomes faster at smaller $V_\text{qp}$, similar to the solid model curves in \cref{fig:subvolumes}(c). This indicates that the smaller quasiparticle volumes induce self-recombination, making the initial decay faster. This happens at only at the smaller $V_\text{qp}$, since for these volumes quasiparticles diffuse to the boundaries in the first few microseconds of the pulse, exactly as the solid model curves predict. We therefore conclude that quasiparticle diffusion is not orders of magnitude smaller than expected, and $D_\text{qp}$ aligns with \cref{eq:diffqp} within an order of magnitude. The measured non-exponential pulse shape for large $V_\text{qp}$ (\cref{fig:subvolumes}(b) and \cref{fig:SPRmeasmodel}(b)) is therefore caused by an effect that is different from the quasiparticle dynamics of self-recombination and diffusion described by \cref{eqs:diffRT}.
\section{Discussion}\label{sec:discussion}
\subsection{Non-exponential pulse decay without self-recombination}
\Cref{fig:SPRmeasmodel}(b) shows that the single photon pulse shape is independent of photon energy. That directly excludes any scenario in which self-recombination is responsible for the non-exponential pulse shape. Since a higher photon energy generates more quasiparticles, self-recombination implies a stronger non-exponential pulse shape at higher photon energy, as the dotted lines in \cref{fig:SPRmeasmodel}(c) show. Only when we experimentally enhance the excess quasiparticle density by limiting the quasiparticle volume (\cref{fig:subvolumes}), we observe an effect of self-recombination which is of the same magnitude as predicted by the model (\cref{eqs:diffRT}, solid lines \cref{fig:subvolumes}(c)). Therefore, the non-exponential pulse decay observed for larger quasiparticle volumes ($\gtrsim 10~\text{µm}^3$, such as \cref{fig:SPRmeasmodel}) is not caused by self-recombination, but by a different process.\\
We also exclude the self-recombination scenario presented in Ref. \cite{Hu2024}. There, the authors fit $D_\text{qp}$ and $\eta_\text{pb}$ to the single photon response of TiN MKIDs and obtain a $D_\text{qp}$ that is orders of magnitude lower than theory predicts (\cref{eq:diffqp}). To explain this, the authors assume that a subset of quasiparticles localize. They calculate the localized quasiparticle density as the occupied states below $\Delta_0$ from a broadened density of states with a pair-breaking parameter estimated from a fit to the resonance frequency versus temperature, as set out in Ref. \cite{Driessen2012}. In this way, they calculate an effective diffusion constant that is on the same order as the fitted $D_\text{qp}$. However, localized quasiparticle states reside in the exponential subgap tail \cite{Bespalov2016a,Feigelman2012,Skvortsov2013}, not in the broadened coherence peak. The subgap tail spans a much smaller area and has been omitted in their analysis and the resonance frequency fits \cite{Driessen2012}. Besides that, they find from the fitting that $\eta_\text{pb}$ depends on bath temperature and becomes higher than the theoretical maximum of $59\%$ \cite{Guruswamy2014} at temperatures $T/T_\text{c}>0.1$, which cannot be physically correct.\\
In contrast, we here find that $\eta_\text{pb}=0.59$ (theoretical estimate) and $D_\text{qp}$ (\cref{eq:diffqp}, independently measured) align well with our experiment, both in pulse height (\cref{fig:SPRmeasmodel}(b)) and induced self-recombination by small quasiparticle volumes (\cref{fig:subvolumes}). Moreover, the photon energy independent pulse shape in \cref{fig:SPRmeasmodel}(b) rules out any self-recombination process as a cause for the non-exponential decay in these larger quasiparticles volumes, including self-recombination that is enhanced by slow diffusion. 

\subsection{From mobile to localized quasiparticle recombination}
\begin{figure*}
	\includegraphics[width=.7\textwidth]{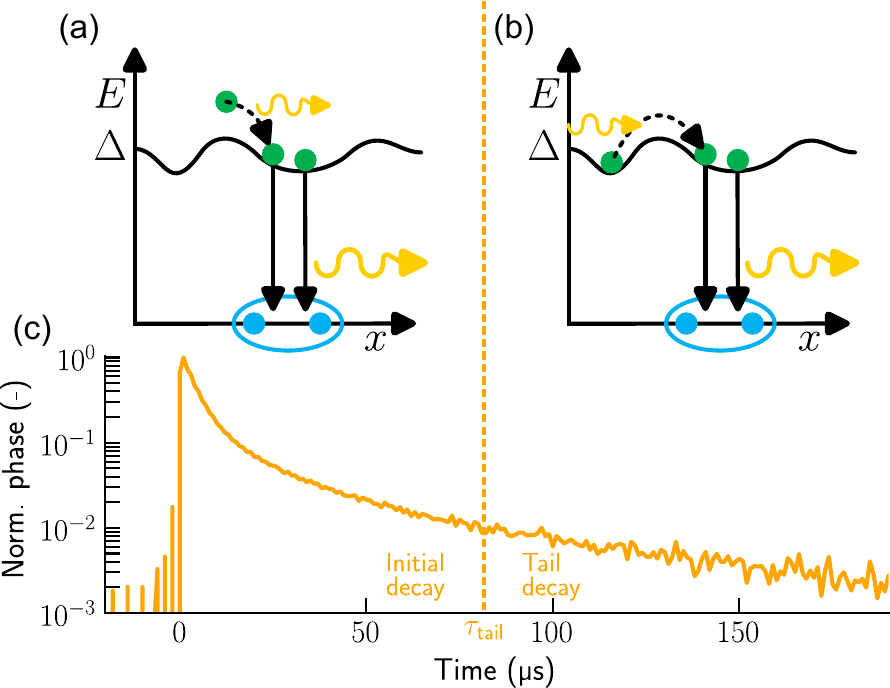}
	\caption{\label{fig:loc-enh-rec}\textbf{Schematic of quasiparticle localization causing the non-exponential pulse shape.} \textbf{(a)}: Recombination of a mobile quasiparticle, enhanced by energy relaxation via phonon emission. Due to the locally suppressed gap, the quasiparticle occupation volume is restricted after relaxation, enhancing recombination. The energy relaxation time dictates the recombination rate, causing the non-exponential decay (panel (c)). The green dots represent quasiparticles, the blue grouped dots represent Cooper-pairs and the yellow wavy arrows represent phonons (the arrow thickness corresponding to the relative energy). \textbf{(b)}: Quasiparticles are localized and recombine after phonon absorption, equivalent to the fluctuation measurements in equilibrium as described in Ref. \cite{deRooij2025a}. In both cases, the phonon scattering limits the decay, resulting in a non-exponential initial decay - the phonon emission time is faster just after photon absorption due to the higher quasiparticle energy. The exponential tail corresponds to the phonon absorption time of quasiparticles in equilibrium. \textbf{(c)}: The average single photon pulse decay for $\beta$-Ta from \cref{fig:RandPulses}(b). The initial and tail decay are indicated. They are separated by the time $\tau_\text{tail}$, obtained from an exponential fit to the tail decay.}
\end{figure*}
While the introduction of the $\tau_\text{tail}$-term in \cref{eq:diffRTqp_dif} decouples the initial and tail decay, it cannot reproduce the initial decay as observed in our measurement (\cref{fig:SPRmeasmodel}(b)). The model still relies on self-recombination term ($R\delta n_\text{qp}^2$) for the non-exponential initial decay, and the pulse shape therefore depends on the excess quasiparticle density, as \cref{fig:SPRmeasmodel}(c) shows.

Instead, the cause of the initial non-exponential pulse decay in \cref{fig:SPRmeasmodel}(b) must originate from a process that is independent of quasiparticle density. This process could be the energy relaxation of individual quasiparticles. After the photon energy has been completely downconverted to quasiparticles ($\eta_\text{pb}=0.59$), these quasiparticles may still have a higher energy than in thermal equilibrium \cite{Kozorezov2012}. At maximum, the average energy of the generated quasiparticles is $\Delta_0/\eta_\text{pb}= 1.7\Delta_0$. Quasiparticles lose this additional energy via inelastic scattering, in particular phonon emission, until they have an energy close to $\Delta_0$. Phonon emission is fast at higher energies and slow at lower energies, as it scales approximately as $\tau_\text{scat}\propto(E_\text{qp} - \Delta_0)^{-3}$ \cite{Kaplan1976}. At a quasiparticle energy of $1.7\Delta_0$ and an effective temperature of $100~\text{mK}$, the phonon emission time is $\tau_\text{scat}=0.1~\text{µs}$. This is the fastest possible phonon emission during the decay, and it is already on the order of our sampling rate ($1~\text{MHz}$). At $1.18\Delta_0$, $\tau_\text{scat}=8~\text{µs}$ \cite{Kaplan1976}, which is on the order of the decay rate just after photon absorption in \cref{fig:SPRmeasmodel}(b). It is therefore likely that the energy relaxation of individual quasiparticles takes place during the pulse decay. At thermal equilibrium, the averaged phonon emission and absorption rates are equal, which coincides with $\tau_\text{tail}$ \cite{deRooij2025a}. Thus, our hypothesis is that the pulse decay is governed by the inelastic phonon scattering time, both in the initial decay and the tail decay.\\
The question now arises: why do we observe the inelastic scattering time rather than the recombination time? As inelastic scattering itself does not change the quasiparticle density, it does not change the complex conductivity enough to be measurable \cite{deRooij2025a}. Therefore, we conclude that quasiparticle recombination is enhanced by inelastic scattering.\\
During the initial decay the photon-generated quasiparticles are mobile, since localized states are lower-energetic, subgap states \cite{Bespalov2016a}. When the quasiparticles relax sufficiently in energy, they localize: their occupation volume is restricted due to a locally suppressed $\Delta$. Subsequently, they recombine rapidly with an equilibrium (i.e., localized \cite{deRooij2025a}) quasiparticle, consistent with the absence of self-recombination. We sketch this hypothesis in \cref{fig:loc-enh-rec}(a). This hypothesis of enhanced recombination due to localization is similar to trap-assisted recombination of electrons and holes in semiconductors (Shockley-Read-Hall) \cite{Shockley1952,Read1965,Hall1952}: the localization sites act as recombination centers for quasiparticles.\\
The enhanced recombination will only occur when the quasiparticles relax in energy enough to be localized. In particular, the average energy lost by electron-phonon scattering at $1.7\Delta_0$ (i.e., the average quasiparticle energy just after downconversion, see above) is $0.58\Delta_0$, resulting in an average quasiparticle energy of $1.12\Delta_0$ \footnote[2]{We calculate the average energy of the emitted phonon by $\int \Omega I(\Omega) d\Omega/ \int I(\Omega) d\Omega$, where $\Omega$ is the phonon energy, $I(\Omega)$ is the integrand of the first line in Eq. (8) of Ref. \cite{Kaplan1976}, and where we use the same integration limits.}. At this energy, quasiparticles are likely still mobile, and we therefore do not observe a decay time of $\tau_\text{scat}(1.7\Delta_0)=0.1~\text{µs}$ just after photon absorption (again, with $T_\text{eff}=100~\text{mK}$). Instead, from \cref{fig:SPRmeasmodel}(b), we observe that the initial decay starts with a decay time of approximately $8~\text{µs}$, corresponding to the electron-phonon scattering time of a quasiparticle with an energy $1.18\Delta_0$ ($\tau_\text{scat}(1.18\Delta_0)=8~\text{µs}$). The average energy after phonon emission is in this case $1.03\Delta_0$, which is much closer to the gap. Therefore, a quasiparticle is more likely to be localized after this relation event. To compare, in Ref. \cite{deRooij2025a} we estimated the deviation from the BCS density of states due to disorder-induced mesoscopic fluctuations to be $0.0014\Delta_0$ for the same $\beta$-Ta film. That is still an order of magnitude smaller than the energy difference after relaxation, $0.03\Delta_0$, but it shows that the effects of disorder, including localization, start to be important at these energy scales. The localized quasiparticle subsequently recombines rapidly with an equilibrium quasiparticle within this localized state. The decay rate just after the photon absorption is thus governed by the relaxation time that localizes quasiparticles. Additionally, when the excess quasiparticle volume is small such as the devices in \cref{fig:subvolumes}, self-recombination within localization sites will result in an even faster initial decay, as we observe in \cref{fig:subvolumes}(b). \\
When the average quasiparticle energy is close to $\Delta_0$ (i.e., on the order of $1.03\Delta_0$) all quasiparticles are localized, and the situation is equivalent to equilibrium. We recently analyzed the equilibrium quasiparticle recombination case in Ref. \cite{deRooij2025a} via fluctuation measurements. In \cref{ap:tail}, we show that the recombination time for fluctuations and $\tau_\text{tail}$ from the single photon pulse are equivalent. In this case, the localized quasiparticles delocalize via phonon absorption, after which they recombine fast within an occupied localization site nearby. We sketch this situation in \cref{fig:loc-enh-rec}(b). The observed decay time is the scattering time of phonon absorption, which is independent of phonon trapping with a membrane \cite{deRooij2025a}. This is consistent with our experimental data (\cref{ap:membrane}).\\
The enhanced mobile recombination (initial decay) transitions to the localized quasiparticle recombination (tail decay) when most quasiparticles have a low enough energy to localize in empty sites. This should happen after a time that is on the order of $\tau_\text{tail}$, as that is the longest time in this process. Indeed, we observe that this transition happens approximately after a time $\tau_\text{tail}$ (\cref{fig:loc-enh-rec}(c)). Furthermore, $\tau_\text{tail}$ is independent of excess quasiparticle density and photon energy, consistent with the pulse shape being independent of photon energy (\cref{fig:SPRmeasmodel}(b)).

To expand on the energy relaxation hypothesis, more detailed modeling of the localization dynamics is needed. The different quasiparticle energies in the initial decay and tail decay invalidate the quasi-equilibrium assumption in \cref{sec:model} and makes the energy-dependence of the localization and recombination rates important. Only adding a third level in \cref{eqs:RTeqs} to account for localized quasiparticles, including localization and delocalization, does not suffice. This will merely result in a double-exponential behavior, reflecting the localization and recombination dynamics. Instead, we observe a gradual transition from initial decay to tail decay in \cref{fig:SPRmeasmodel}(b). A non-equilibrium model describing this behavior would entail setting up kinetic equations \cite{Chang1977a}, and solving them in time (to describe a transient response), space (to account for diffusion and the local character of the localization dynamics) and energy (to account for the non-equilibrium effects). This has not yet been theoretically addressed.\\
The observed difference between the amplitude and phase response in disordered superconductors (both in TiN MKIDs \cite{Gao2012} and here in $\beta$-Ta MKIDs, \cref{ap:ampl}) cannot be easily explained within this energy relaxation hypothesis. The absence of an amplitude tail response implies that the states that the quasiparticle occupy in the tail decay are non-dissipative. As we show in \cref{ap:ampl}, the tail decay reappears when the average quasiparticle energy is increased by either a higher read-out power or a higher temperature. This may also point to the importance of the quasiparticle energy. 

\subsection{Implications for MKIDs}
MKIDs operating at visible and near-infrared wavelengths are pushed towards disordered superconductors. In this wavelength range, patterning absorber or antenna structures is not feasible due to the resolution limits of nanofabrication. Therefore, direct absorption in the superconducting film is required, and a high normal state resistance is needed for high broadband absorption efficiency \cite{Kouwenhoven2022}.\\
A possible concern is that quasiparticle diffusion is slow in disordered superconductors: photon-induced quasiparticles will stay together and self-recombine. Since self-recombination is non-linear with photon energy, this would inherently deteriorate the resolving power. In addition, the resulting non-exponential pulse decay would deteriorate the signal-to-noise ratio.\\
We have shown here, however, that although diffusion is much slower than in conventional superconductors like Al, self-recombination only takes place when we additionally constrain the quasiparticle volume severely (\cref{fig:subvolumes}). Therefore, disorder does not induce self-recombination for typical MKIDs made from moderately disordered superconductors ($\sim 200~\text{µ}\Omega\text{cm}$).

Nevertheless, we observe strong a non-exponential single photon pulse response over the entire wavelength range from $402~\text{nm}$ to $1545~\text{nm}$ (\cref{fig:SPRmeasmodel}(b)). We attribute this non-exponential decay to the energy relaxation of quasiparticles that localize and recombine rapidly on-site. In contrast to self-recombination, the pulse shape is not dependent on photon energy. Therefore, the resolving power is not affected by a non-linearity with photon energy. However, the signal-to-noise ratio is lower for these non-exponential pulses compared to an exponential decay (see \cref{fig:RandPulses}(b)). As we show in \cref{ap:R}, the resolving power for the MKIDs used here (\cref{fig:SPRmeasmodel}) is in the range from $R=7$ to $R=20$ (from $1545~\text{nm}$ to $402~\text{nm}$ photons respectively), and it is limited by the signal-to-noise ratio for the larger wavelengths ($\gtrsim 980~\text{nm}$). Apart from limiting $R$, the non-exponential decay causes a longer deadtime for photon energy resolving MKIDs: most of the photon energy information is in the fast initial decay, while the slow exponential tail causes a baseline error for subsequent photon pulses.\\
Ultimately, this poses a trade-off between photon absorption efficiency and signal-to-noise ratio for photon energy-resolving MKIDs in the visible wavelength range. Moving to disordered superconductors favors the broadband photon absorption efficiency, while it induces a fast, non-exponential decay which deteriorates the signal-to-noise ratio and increases the deadtime.
\section{Conclusion}\label{sec:conclusion}
We showed that, contrary to common belief, the non-exponential decay of the single photon response of a disordered superconductor is not caused by self-recombination of excess quasiparticles. The observed pulse shape is independent of photon energy, which excludes any type of self-recombination, including enhanced self-recombination by slow quasiparticle diffusion due to disorder. By confining the excess quasiparticles in various volumes, we induced self-recombination at the smallest volumes and therefore validated the quasiparticle recombination and diffusion model and parameters. The additional non-exponential decay must therefore be an effect different from diffusion and self-recombination.\\
We hypothesize that the non-equilibrium quasiparticles relax in energy during the pulse decay and localize in suppressed gap regions. This way, recombination is enhanced within the localization sites, causing the non-exponential decay. During the exponential tail decay, the quasiparticles are localized and delocalization via phonon absorption limits the recombination, which is consistent with the equilibrium measurements \cite{deRooij2025a}.\\
This effect of disorder on the single photon pulse shape implies a trade-off between the signal-to-noise ratio (reduced by the non-exponential decay) and photon absorption efficiency (enhanced by disorder) for photon energy-resolving MKIDs operating at visible and near-infrared wavelengths.

\section*{Acknowledgements}
P.J.d.V. acknowledges support by the Netherlands Organisation for Scientific Research NWO (Projectruimte 680-91-127 and \href{https://doi.org/10.61686/GHCPG88491}{Vidi Grant 213.149)}. J.J.A.B. acknowledges support by the European Research Council ERC (Consolidator Grant No. 648135 MOSAIC).\\


\section*{Data availability}
All data and analysis scripts used in this study have been deposited in the Zenodo database under accession code 25483903: \href{https://doi.org/10.5281/zenodo.25483903}{10.5281/zenodo.25483903}. 
\appendix
\crefalias{section}{appendix}
\section{Tail-lifetime: localized recombination}\label{ap:tail}
\setcounter{figure}{0}
\renewcommand{\thefigure}{A\arabic{figure}}
\begin{figure}
	\includegraphics[width=.9\columnwidth]{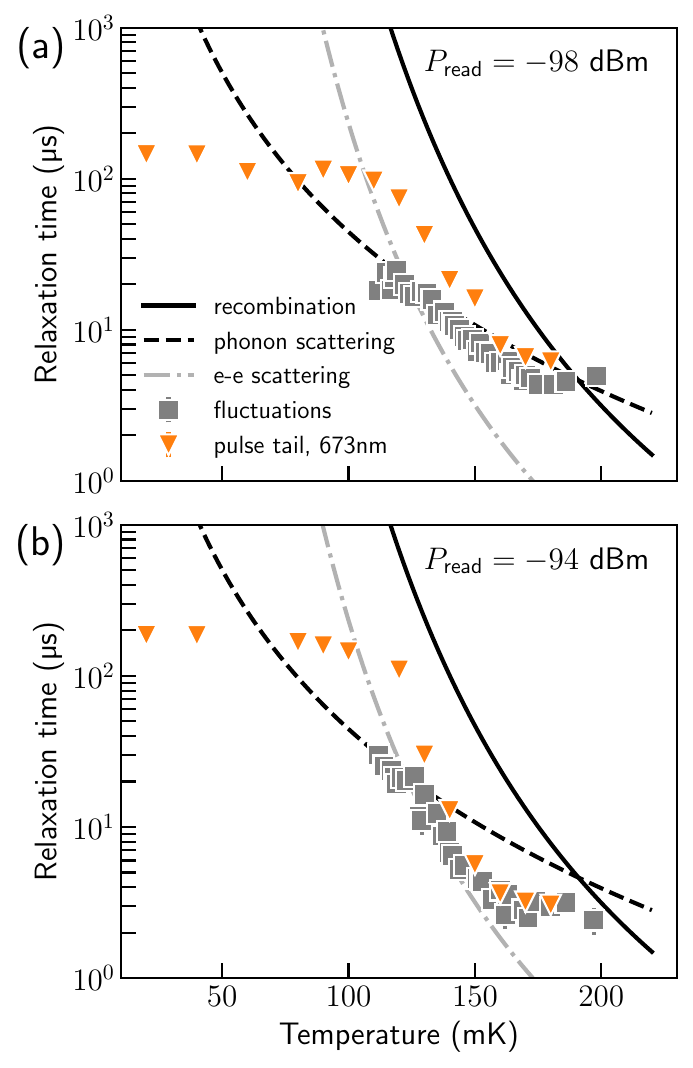}
	\caption{\label{fig:tau_noise_pulses}Quasiparticle relaxation time versus temperature measured from quasiparticle fluctuations and an exponential fit to the tail decay of a single photon excitation (see \cref{fig:RandPulses}(b)), as measured in the same cooldown. The fluctuation results are the same as the membrane resonator in Ref. \cite{deRooij2025a}. Error bars indicating the statistical fit errors are smaller than the data points and are not shown. The black solid and dashed lines are from theory without fit parameters, for quasiparticle recombination and (2D) phonon absorption (scattering), respectively \cite{Reizer1986,Devereaux1991a}. The gray dash-dotted line is for electron-electron scattering \cite{Reizer2000}. See Ref. \cite{deRooij2025a} for details.}
\end{figure}
To find the tail decay time, $\tau_\text{tail}$, we fit an exponential decay to the tail of the pulse. The end of the fit range is chosen as the first data point that is below the standard deviation ($1\sigma$) of the noise, as estimated from the data $100~\text{µs}$ before the pulse start. This ensures we are not biased to longer decays times due to small secondary peaks in the tail. The beginning of the fit range is chosen halfway between the pulse start to the end time point. An example of this fit is shown in \cref{fig:RandPulses}(b) as the black line, which spans the fit range.

The resulting tail decay time is shown in \cref{fig:tau_noise_pulses} as a function of temperature. Panels (a) and (b) are for the lower read-out power (as used in the other experiments presented here) and an increased read-out power, respectively. We compare the obtained decay times to the relaxation times obtained from quasiparticle fluctuation measurements from Ref. \cite{deRooij2025a}, which are the gray squares. The recombination time, phonon scattering time and electron-electron scattering time from theory, without fit parameters, are shown by the black solid, dashed and gray dashed-dotted line, respectively \cite{deRooij2025a}.\\
We observe that the pulse tail decay time (orange triangles) aligns with the relaxation time obtained from quasiparticle fluctuation measurements (gray squares) for high temperatures ($>130~\text{mK}$). This is expected based on the fluctuation-dissipation theorem \cite{Kubo1966}, i.e., the fluctuations in equilibrium and a small non-equilibrium excitation have the same time constant. This correspondence has also been confirmed in Al superconducting resonators \cite{deVisser2011}. In contrast to Al, the quasiparticle relaxation time is given by the phonon scattering time for $\beta$-Ta, which we explained in Ref. \cite{deRooij2025a} as the recombination of localized quasiparticles.\\
Interestingly, for higher read-out power (\cref{fig:tau_noise_pulses}(b)) and at higher temperatures ($>130~\text{mK}$) both the tail decay time and the quasiparticle fluctuation timescale follow the electron-electron scattering relaxation time (gray dashed-dotted line). This scattering time dictates relaxation of the non-equilibrium quasiparticle distribution sustained by the microwave photon absorption \cite{Fischer2023,Goldie2012}. This could indicate that, at high read-out powers, quasiparticles delocalize by microwave photon absorption, instead of thermal phonons, after which they recombine on-site \cite{deRooij2025a}.

At lower temperatures ($<130~\text{mK}$), the pulse tail decay time is significantly longer than the relaxation time extracted from quasiparticle fluctuations. The reason for this is not clear. 
Below $100~\text{mK}$, the tail decay time saturates to approximately $100~\text{µs}$. This saturation time is constant for different read-out powers. We therefore take $100~\text{mK}$ as the effective electronic temperature, as stated in \cref{sec:model}. \\
Note that the definition of an effective temperature is only valid if the thermalization of the distribution function is faster than the observed dynamics. The electron-electron and electron-phonon scattering is however considerably slow in disordered superconductors at low temperatures \cite{Reizer1986,Reizer2000} (dashed and gray dash-dotted lines in \cref{fig:tau_noise_pulses}). Therefore, the effective temperature assumption might be invalid, and an energy-dependent approach must be considered, as we argued in \cref{sec:discussion}.

\section{Dissipative vs. inductive response}\label{ap:ampl}
\setcounter{figure}{0}
\renewcommand{\thefigure}{B\arabic{figure}}
\begin{figure*}
	\includegraphics[width=.8\textwidth]{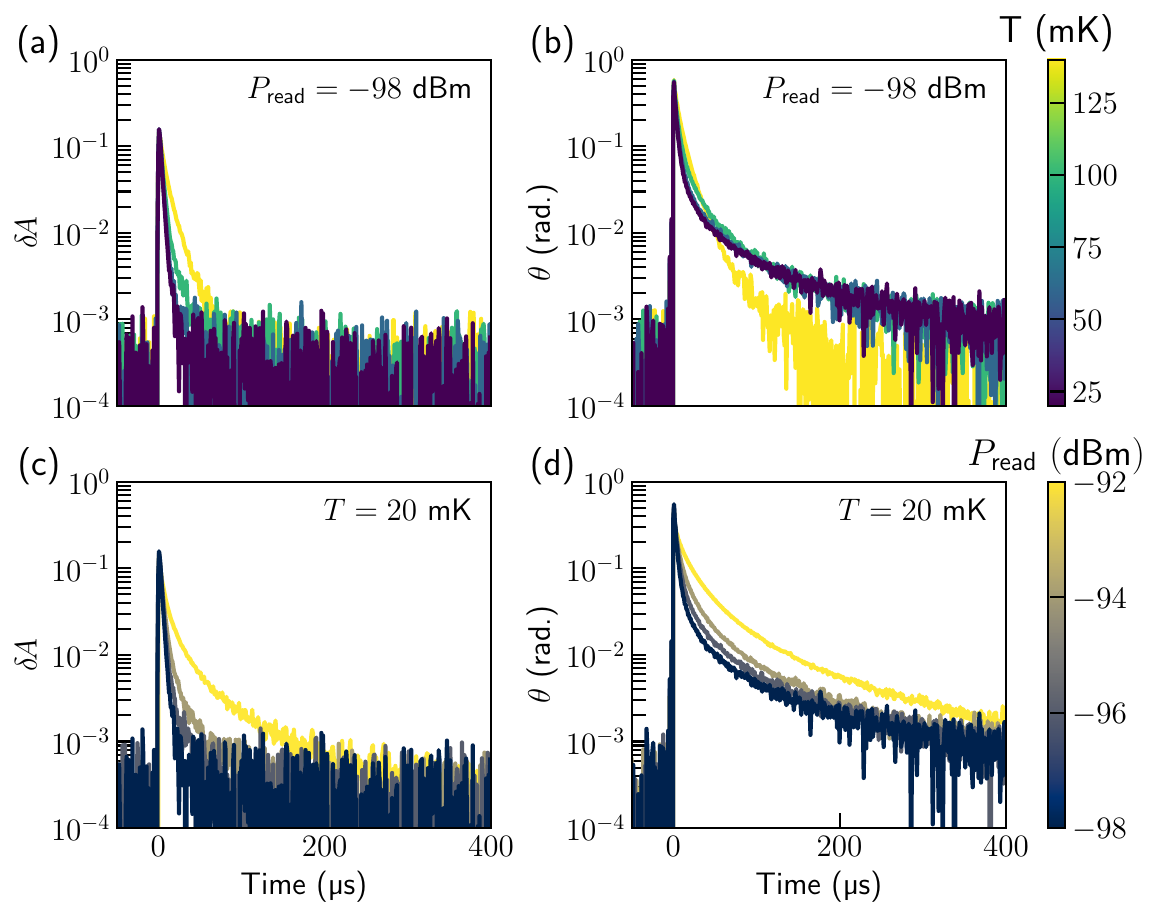}
	\caption{\label{fig:ampphase_diff}Averaged amplitude ((a) and (c)) and phase ((b) and (d)) response to a $673~\text{nm}$ single photon, for varying temperature ((a) and (b)) and read-out power ((c) and (d)). The darkest curves in (a) and (b) are identical to the dark curves in (c) and (d). The data is from the same MKID as in \cref{fig:tau_noise_pulses}.}
\end{figure*}
At low temperatures ($<100~\text{mK}$) and at low read-out powers ($<-94~\text{dBm}$), we observe the tail decay in the inductive response (phase) only, and not in the dissipative response (amplitude). This is shown in \cref{fig:ampphase_diff}. For the amplitude response, we only observe the fast initial decay in this regime. When increasing either temperature or read-out power, the tail decay reappears in amplitude and the amplitude and phase response match.\\
Similar observations have been made in the dissipative and inductive response of disordered TiN resonators, which were linked to quasiparticle localization \cite{Gao2012}. It was suggested that there are non-dissipative quasiparticle bound states inside the gap at low energies. For these states to be non-dissipative, microwave photon absorption must be forbidden, or at least highly suppressed. This implies that there is a subgap band, akin to a Yu-Shiba-Rusinov band \cite{Yu1965,Shiba1968,Rusinov1969,Balatsky2006}, that is occupied by the majority of quasiparticles and has an energy at least $\hbar\omega_0$ lower than the continuum ($<\Delta-\hbar\omega_0$), with $\omega_0$ the angular resonance frequency. Electronic disorder in the form of an inhomogeneous pairing potential additionally introduces broadening of these bands and the coherence peak \cite{Fominov2016}, and enhance the localization effects \cite{Bespalov2019}.\\
If such a band exists, the quasiparticle dissipation ($\sigma_1$, the real part of the complex conductivity) is reduced, since transitions to states with $\hbar\omega_0$ more energy are suppressed \cite{Fominov2016}. When the temperature is increased, the average quasiparticle energy increases and these transitions might become possible again, consistent with \cref{fig:ampphase_diff}(a). When increasing read-out power, the amplitude tail decay also reappears (\cref{fig:ampphase_diff}(c)), which likewise indicates a higher average quasiparticle energy. An Eliashberg-type non-equilibrium scenario \cite{Goldie2012,deVisser2014b,Eliashberg1972} can not cause this, since the photon absorption is reduced. However, as we have shown in Ref. \cite{deRooij2025} for Al, the read-out power induced heating does not follow the Eliashberg-type non-equilibrium scenario. A different mechanism that simply increases the effective quasiparticle temperature by the read-out power might be present here as well. Thus, the phenomenology as observed in \cref{fig:ampphase_diff} may be explained by localized states that are isolated from the continuum by at least $\hbar\omega_0$. A higher read-out power or bath temperature heats the quasiparticle system, allowing dissipative transitions, resulting in the reappearing of the tail decay in the amplitude response.
However, we must note that this scenario requires a specific density of states shape or, equivalently a rather specific magnetic impurity concentration. For our sample, a small concentration of magnetic impurities might reside in the native Ta-oxide layer \cite{Arabi2025}. However, we deem it very unlikely that this specific concentration is met in all our devices and the TiN devices of Ref. \cite{Gao2012}.\\

A different explanation would be a non-equilibrium feedback effect of the read-out power. This can be both an effect of the non-linear kinetic inductance \cite{Rouble2026a} or of the non-equilibrium distribution of quasiparticle due to read-out power \cite{Goldie2012,deVisser2014b,Fischer2023,Vignati2021}. The kinetic inductance feedback is an effect of current: if the kinetic inductance changes, the resonance frequency changes and the probe signal is differently coupled to the resonator, changing the kinetic inductance. The quasiparticle feedback is an effect of microwave photon absorption: a quasiparticle can gain $>2\Delta_0$ energy by absorbing many microwave photons successively, and emit a pair-breaking phonon, generating more quasiparticles, which can absorb photons. Both these effects are likely to be enhanced by disorder, since disordered superconductors have a high kinetic inductance and a weak electron-phonon coupling \cite{Reizer1986}.\\
If the kinetic inductance feedback would dominate, this could explain why the tail decay is only observed in phase (the inductive response) \cite{Rouble2026a}. However, both these feedback effects should scale with $P_\text{read}$, while from \cref{fig:ampphase_diff}(d) it is clear that the tail decay in phase does not disappear but saturates at low read-out powers. Therefore, for the low read-out power used in \cref{fig:SPRmeasmodel} and \cref{fig:subvolumes} both the quasiparticle and kinetic inductance feedback effects are not likely to play a role. At higher read-out powers, these effects are more likely to play a role, and the reappearance of the tail decay in amplitude might signal an effect of the quasiparticle feedback with read-out power. Therefore, the difference in dissipative and inductive response as Ref. \cite{Gao2012} and we (\cref{fig:ampphase_diff}) observed for disordered superconductors therefore remains largely unexplained.

\section{Effect of the membrane}\label{ap:membrane}
\setcounter{figure}{0}
\renewcommand{\thefigure}{C\arabic{figure}}
\begin{figure}
	\includegraphics[width=.9\columnwidth]{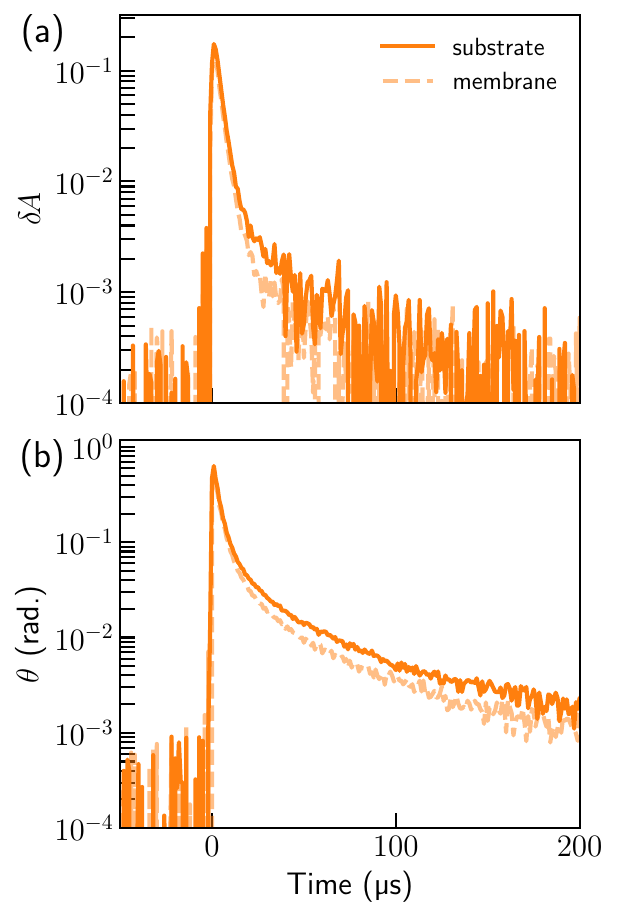}
	\caption{\label{fig:memsub}Averaged single photon response in amplitude (a) and phase (b), for a membrane (solid line) and substrate (dashed, transparent line) MKID. The photon wavelength is $673~\text{nm}$, bath temperature is set to $T=20~\text{mK}$ and the read powers are $-99~\text{dBm}$ for the membrane MKID and $-100~\text{dBm}$ for the substrate MKID, such that the internal power is equal within $0.5~\text{dB}$. The membrane data is the same as in \cref{fig:SPRmeasmodel}(b), orange curve.}
\end{figure}
\Cref{fig:memsub} compares the single photon response of $\beta$-Ta on membrane (solid line) or on substrate (dashed line). The pulse response for different wavelengths, bath temperatures and read-out powers (keeping the internal power of the two MKIDs the same) look similar. From this, we conclude that the single photon pulse response is not dependent on phononic environment of the $\beta$-Ta absorber. Thus, the quasiparticle recombination dynamics is not influenced by phonon trapping, which is in stark contrast with Al, where the membrane enhanced the decay time by more than an order of magnitude \cite{deRooij2021,deVisser2021}.

\section{Resolving power}\label{ap:R}
\setcounter{figure}{0}
\renewcommand{\thefigure}{D\arabic{figure}}
\begin{figure*}
	\includegraphics[width=.8\textwidth]{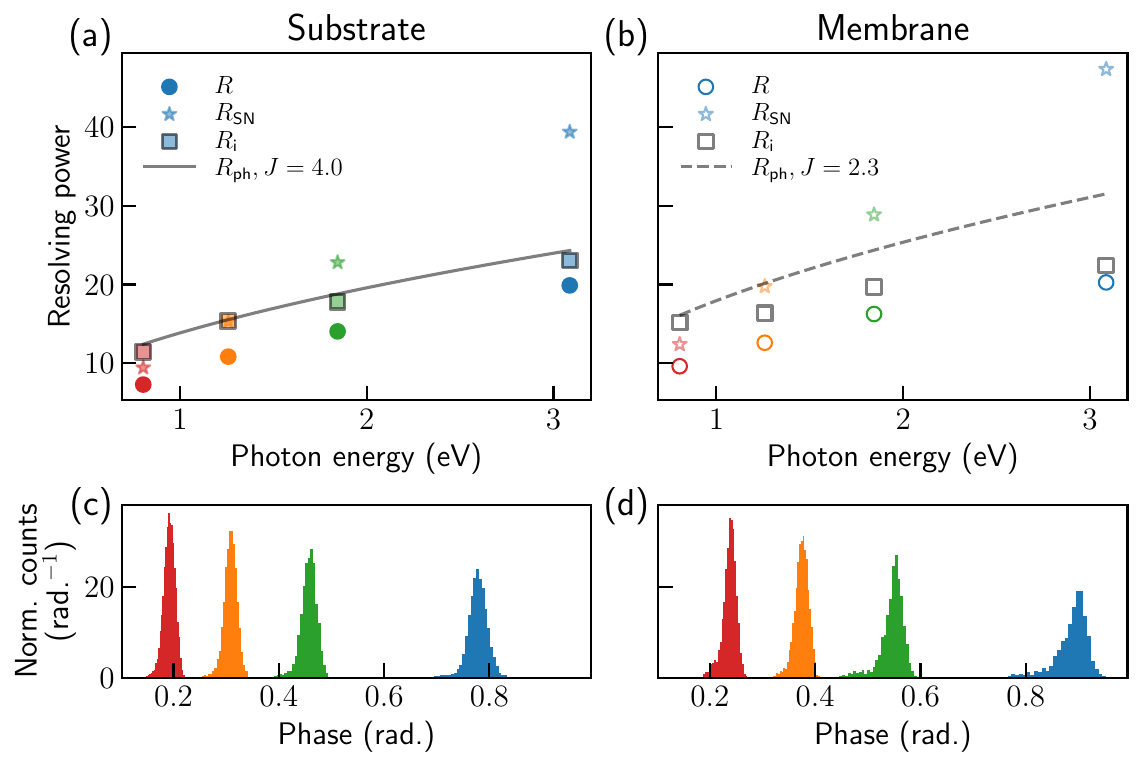}
	\caption{\label{fig:R}Resolving power of the $\beta$-Ta MKIDs used in this study and in Ref. \cite{deRooij2025a}. \textbf{(a)}: Resolving power of an MKID with the $\beta$-Ta on SiN-on-Si substrate and \textbf{(b)} on a SiN membrane.  $R_\text{SN}$ is resolving power related to signal-to-noise ratio and $R_\text{i}$ is the intrinsic resolving power. The line gives the expected resolving power limited by the Fano fluctuations in the downconversion process and hot phonon loss, which is characterized by $J$. We set $J$ to match the $R_\text{i}$ of the $1545~\text{nm}$ data (lowest energy, red), see the legends. \textbf{(c)} and \textbf{(d)}: The histograms of the single photon pulse amplitudes as obtained from an optimal filtering estimate. The resolving powers (dots and circles in (a) and (b)) are obtained from the average divided by the full width at half maximum, as estimated from a Gaussian kernel density estimate applied to these histograms.}
\end{figure*}
In \cref{fig:RandPulses}(a) we showed that it is experimentally hard to obtain a high resolving power with MKIDs made from disordered superconductors. This hinders the simultaneous optimization of the resolving power and photon absorption efficiency for energy resolving MKIDs in the visible wavelengths range. As \cref{fig:RandPulses} also shows, the $\beta$-Ta MKIDs presented in this study obtain the highest resolving power to date for disordered materials ($\rho_\text{N}>100~\text{µ}\Omega\text{cm}$). Here, we show how these results were obtained.\\
We start with the set of extracted single photon pulses as explained in \cref{subsec:setupmeas}. We calculate the resolving power following Refs. \cite{Kouwenhoven2023,deVisser2021}. For each extracted single photon pulse (after upsampling for alignment and downsampling), we estimate the pulse amplitude as,
\begin{equation}\label{eq:optA}
	A =\left. \int_{\infty}^{-\infty}\frac{\theta(f)M^*(f)}{|N(f)|^2}df\right/\int_{\infty}^{-\infty} \frac{|M(f)|^2}{|N(f)|^2}df.
\end{equation}
Here, $\theta(f)$ is the Fourier transform of the single photon phase response, where we normalized the pulse maximum to 1. $M(f)$ is the pulse model, which we set as the Fourier transform of the average pulse response, such as shown in \cref{fig:RandPulses}(b), \cref{fig:SPRmeasmodel}(b) and \cref{fig:subvolumes}(b). $N(f)$ is the noise model, which we determine from a 40-seconds time stream with the laser turned off. We cut the time stream into segments of the same length as the extracted pulses, filter out segments with random energy hits such as cosmic rays, Fourier-transform the segments and average the energy spectral densities. By computing the pulse amplitude with \cref{eq:optA}, we extract the optimal energy estimation from the single photon pulse as a least-square fit with the noise power as inverse weights \cite{Irwin1995a}. \\
We make a histogram of the pulse amplitudes and get the resolving power as $R=\mu/\text{FWHM}$, with the average $\mu$ and full width at half maximum (FWHM) from a Gaussian kernel density estimate of the main peak in the histogram. The results are shown in \cref{fig:R}(a) and (b) as the dots (substrate) and circles (membrane). \Cref{fig:R}(c) and (d) show the obtained histograms.

To obtain more insight into the contributions to $R$, we calculate the resolving power as a result of the finite signal-to-noise ratio \cite{deVisser2021},
\begin{equation}
	R_\text{SN} = \frac{\bar{A}}{2\sqrt{2\ln 2}}\sqrt{\int_{\infty}^{-\infty}\frac{|M(f)|^2}{|N(f)|^2}df}.
\end{equation}
where $\bar{A}$ is the average pulse amplitude. $R_\text{SN}$ is shown in \cref{fig:R}(a) and (b) as the stars. As expected, $R_\text{SN}$ is linear with photon energy.\\
We call all other contributions to $R$ together the intrinsic resolving power, $1/R_\text{i}^2 = 1/R^2 - 1/R_\text{SN}^2$. We show these as squares in \cref{fig:R}(a) and (b). From these figures, it is clear that for the low photon energies, the signal-to-noise ratio is limiting the resolving power. Therefore, the fast, non-exponential single photon pulse shape for disordered superconductors contributes to a lower $R$ for wavelengths $\gtrsim980~\text{nm}$. For smaller wavelengths, an intrinsic mechanism is limiting $R$. \\
Furthermore, we now see that the higher resolving power for the membrane MKID at $986~\text{nm}$, as shown in \cref{fig:RandPulses}(a), is mainly due to the higher signal-to-noise ratio of this MKID. The fact that these MKIDs perform significantly better than the $\beta$-Ta MKIDs studied in Ref. \cite{Kouwenhoven2023}, might due to the different MKID designs. Here, we optimize for low TLS noise by the large-footprint NbTiN capacitors ($\sim600\times600\text{µm}$) \cite{deRooij2025a} and design for a wide, uniform current density in the $\beta$-Ta (see \cref{fig:SPRmeasmodel}(a)), while Ref. \cite{Kouwenhoven2023} minimizes the MKID footprint ($150\times150~\text{µm}$) and meanders the $\beta$-Ta inductor. A non-uniform current density can degrade the resolving power by variations in quasiparticle responsivity to different photon absorption locations. This effect is enhanced in disordered superconductors, since quasiparticle diffusion is slow.

Apart from the signal-to-noise ratio, a known limit to $R$ is the variance in the downconversion process. As mentioned before, the process of converting the photon energy to quasiparticles has an intrinsic maximum efficiency of $\eta_\text{pb}=0.59$ \cite{Guruswamy2014}, as confirmed for our MKIDs in \cref{fig:SPRmeasmodel}(b). This statistical process has a variance in the number of quasiparticles created, which results in a variation in pulse heights for the same photon energy. This is known as Fano fluctuations \cite{Kozorezov2006,Kozorezov2007,Kozorezov2008,Kozorezov2017} and has a Fano factor of $F=\sigma_{N_\text{qp}}^2/\bar{N}_\text{qp}=0.2$ \cite{Rando1992,Kurakado1982}, which is calculated with the BCS density of states, a Debye-type phonon density of states and inelastic quasiparticle-phonon scattering rates \cite{Kaplan1976}.\\
Additionally, phonons can escape from the sensitive inductive element of the MKID, which differs from pulse to pulse. When this happens early in the downconversion process, a significant portion of the photon energy is lost and the pulse height is reduced. This results in an additional pulse height variance. The variance of hot phonon loss is characterized by a factor $J$, such that the resolving power due to downconversion effects is given by \cite{Kozorezov2007,Kozorezov2008},
\begin{equation}\label{eq:Rph}
	R_\text{ph} = \frac{1}{2\sqrt{2\ln 2}}\sqrt{\frac{\eta_\text{pb}^\text{max}E_\gamma}{\Delta_0 (F(1-\chi_\text{a}) + J)}},
\end{equation}
where $\eta_\text{pb}^\text{max}=0.59$, $E_\gamma$ is the photon energy and $\chi_\text{a}$ is the average faction of energy that leaves the superconductor as athermal phonons (i.e., $\eta_\text{pb}=\eta_\text{pb}^\text{max}(1 - \chi_\text{a})$). Since our measured $\eta_\text{pb}$ is indistinguishable from $\eta_\text{pb}^\text{max}$ (\cref{fig:SPRmeasmodel}(b)), we take $\chi_\text{a}=0$.\\
When we set $J=0$ in \cref{eq:Rph}, we obtain the Fano limit of the resolving power, which for the $\beta$-Ta studied here is equal to 55 at $1545~\text{nm}$ and 108 at $402~\text{nm}$. 
In \cref{fig:R}(a) and (b) we show \cref{eq:Rph} with $J$ set such that $R_\text{ph}=R_\text{i}$ at the lowest photon energy (red, $1545~\text{nm}$). For the substrate case (panel (a)), we observe the predicted behavior of $R_\text{i}\propto\sqrt{E_\gamma}$. It is therefore likely that the resolving power for higher photon energies ($\lesssim 980~\text{nm}$) is limited by hot phonon loss. \\
For the membrane case (panel (b)), we observe a lower $J$, which is to be expected since the membrane traps the phonons in the superconductor. For example, a study on Al absorbers showed that the factor $J$ decreased from 3.1 to 0.38 when moving from Al on substrate to Al on membrane \cite{deVisser2021}. However, for the $\beta$-Ta studied here the decrease in $J$ is not as dramatic. Moreover, the $R_\text{i}\propto \sqrt{E}$ dependence is not observed for the membrane MKID. Therefore, the measured resolving power is likely to be limited by another process. We exclude effects of the non-linearity of phase with photon energy to limit $R$ \cite{Kouwenhoven2023,Zobrist2021}, since the phase response is always lower than $1~\text{rad.}$ (see the x-axis in \cref{fig:R}(d)). \\
From the histograms in \cref{fig:R}(d) we see additional lower energy pulses compared to the membrane case (c), just below the main peak. This is the best visible in the high photon energy data (blue, $402~\text{nm}$). These additional pulses could be secondary hits in the membrane or in the part of the NbTiN that is also suspended on the membrane \cite{deRooij2025a,deVisser2021}. Therefore, adding microlenses \cite{Kouwenhoven2023} and possibly an optical stack \cite{Kouwenhoven2022} to enhance the photon absorption efficiency of these MKIDs might increase the resolving power further.
\clearpage
\bibliography{disSPR}
\end{document}